\documentclass[10pt,letterpaper]{article}
\usepackage{times}
\usepackage{arxiv}
\usepackage[T1]{fontenc}
\usepackage{graphicx,booktabs,tabularx,array}
\usepackage{amsmath,amssymb}
\usepackage{xcolor}
\usepackage{colortbl}
\definecolor{tablegroup}{gray}{0.94}
\usepackage[round,authoryear]{natbib}
\AtBeginDocument{\def\natexlab#1{}}
\usepackage{microtype}
\usepackage{xurl}
\usepackage[hidelinks]{hyperref}
\hypersetup{
  pdftitle={MovingListenerBench: Spatial Audio Reasoning When the Source, the Listener, or Both Move},
  pdfauthor={Zhengding Luo, Haowen Li, Haozhe Ma, Yanghao Zhou, Boxiang Wang, Yang Xiao, Wenwu Wang, Woon-Seng Gan},
  pdfkeywords={spatial audio, audio-language models, embodied perception, evaluation}
}
\renewcommand{\shorttitle}{MovingListenerBench}
\title{MovingListenerBench: Spatial Audio Reasoning\\When the Source, the Listener, or Both Move}
\author{%
  \textbf{Zhengding Luo\textsuperscript{1} \quad Haowen Li\textsuperscript{1} \quad
    Haozhe Ma\textsuperscript{2} \quad Yanghao Zhou\textsuperscript{3}}\\
  \textbf{Boxiang Wang\textsuperscript{1} \quad Yang Xiao\textsuperscript{4} \quad Wenwu Wang\textsuperscript{5} \quad
    Woon-Seng Gan\textsuperscript{1}}\\[4pt]
  {\normalfont\small \textsuperscript{1}School of Electrical and Electronic Engineering, Nanyang Technological University, Singapore}\\
  {\normalfont\small \textsuperscript{2}Tencent Hy Frontier Lab, Singapore \qquad
    \textsuperscript{3}National University of Singapore, Singapore}\\
  {\normalfont\small \textsuperscript{4}The University of Melbourne, Australia \qquad
    \textsuperscript{5}University of Surrey, UK}%
}
\date{}

\newcommand{\blfootnote}[1]{%
  \begingroup
  \renewcommand\thefootnote{}\footnote{#1}%
  \addtocounter{footnote}{-1}%
  \endgroup
}

\begin{document}
\maketitle
\blfootnote{Benchmark and code: \url{https://github.com/Luo-Zhengding/MovingListenerBench}}
\vspace{-2.5\baselineskip}
\enlargethispage{3\baselineskip}
\suppressfloats[t]

\begin{abstract}
A listener's head rotation or translation changes the perceived direction or distance of a sound source even when the source itself stays fixed. Both listener motion and source motion therefore change what is heard. Existing spatial audio benchmarks primarily assess source localization and tracking, with limited coverage of the acoustic consequences of listener motion. We introduce MovingListenerBench to evaluate the spatial perception and reasoning of large audio-language models (LALMs) under listener and source motion. Its 6 task families and 22 subtypes include tracking a moving source, predicting the effects of successive listener movements, and selecting all motions consistent with a recording. We render each scene with and without room reflections in both binaural and first-order Ambisonic (FOA) formats. Pairing the same 2,150 questions with all four versions yields 8,600 question--audio pairs. Evaluating 19 models shows that strong localization does not ensure accurate reasoning about listener motion. On head rotation, no configuration other than Qwen3.8-Omni-Flash with reasoning exceeds its random baseline, and within the translation family one configuration judged distance with 91.43\% accuracy while identifying the direction of the listener's step with 1.76\%. A text-only diagnostic shows that the two groups fail at different stages: accurate spatial hearing and reliable motion reasoning are both required.\end{abstract}

\section{Introduction}
\label{sec:intro}
Embodied artificial intelligence (AI) and world models offer potential applications for large audio-language models (LALMs) that interpret and predict how actions change auditory observations. A key challenge for such models is that listener head rotation and translation can alter a source's perceived direction or distance even when the source remains stationary. A rightward head turn, for example, can shift a sound from straight ahead to the listener's left. Interpreting these changes requires keeping track of how the listener has turned and moved, as well as how the source has moved. Different movements may also produce the same relative direction change, allowing multiple motion explanations to remain compatible with the available directional cues.

\begin{figure}[!htp]
\centering
\includegraphics[width=\textwidth]{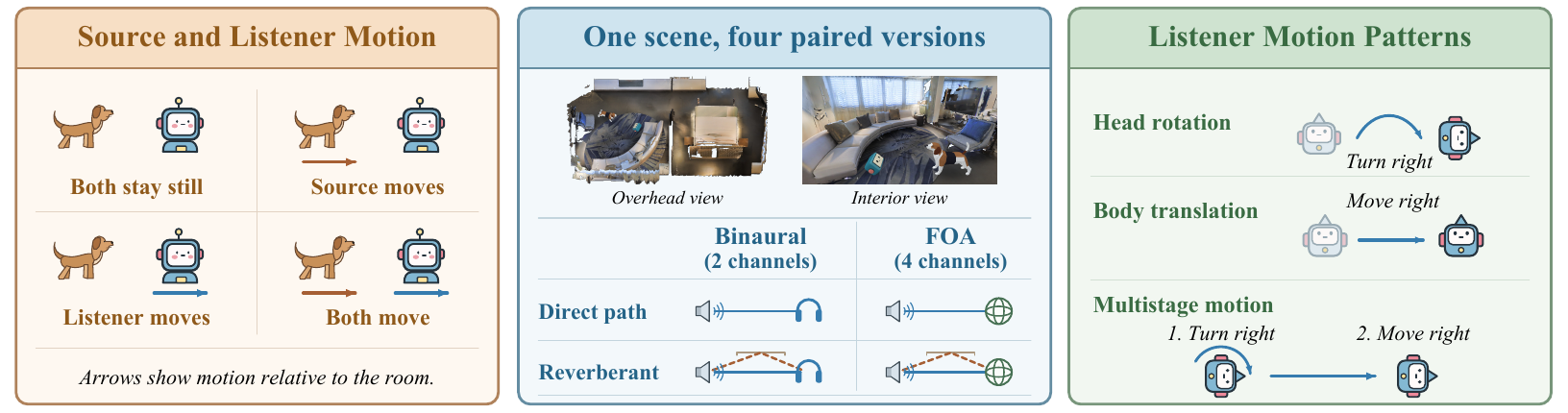}
\caption{Key features of MovingListenerBench: source and listener motion settings (left), four paired audio versions of each scene (center), and head rotation, translation, and multistage listener motion (right).}
\label{fig:highlights}
\end{figure}

Spatial audio research has largely focused on sound sources. SpatialSoundQA evaluates source identity, localization, distance, and spatial relations in static scenes~\citep{bat,SAIL}. STAR-Bench, AudioMotionBench, and ST-AudioQA extend evaluation to moving-source perception, trajectory tracking, and spatio-temporal reasoning~\citep{starbench,audiomotionbench,Spatio-Temporal}. MASU and SpheraQA include hypothetical turns specified in text given an initial recording~\citep{masu,spheraaudio}, while OmniEchoBench evaluates camera rotation with audiovisual input and listener translation through sound-guided navigation~\citep{omniecho}. Coverage remains limited for audio-only tasks that use recordings from different listener poses to test fixed-source consistency and identify multiple motions compatible with heard changes in direction.

We introduce MovingListenerBench to evaluate LALMs' spatial perception and reasoning under listener head rotation, translation, and source motion. Figure~\ref{fig:highlights} summarizes the benchmark's key features. The benchmark presents recordings from different stationary poses or along continuous motion trajectories. Tasks ask models to infer movement, predict the acoustic consequences of actions, test fixed-source consistency, and select all motions compatible with the heard directional changes. Each scene is rendered in binaural and first-order Ambisonic (FOA) formats, both with and without room reflections. The four versions share the source excerpt, geometry, timing, gain, and answer, enabling paired comparisons of format and acoustic condition. The benchmark contains 2,150 distinct questions across 6 task families and 22 subtypes; pairing each question with all four audio versions yields 8,600 evaluation instances.

We evaluate 19 LALMs and find that strong static localization does not ensure listener-motion reasoning. On direct-path FOA, Qwen3.8-Omni-Flash achieves 96.0\% on static perception but only 1.76\% on four-option translation-direction questions, against a 25\% random baseline. Its medium follow-up reaches 84.12\% on the same translation-direction prompts and audio. A 1,760-question text-only diagnostic further examines reasoning with correct spatial descriptions: MiDashengLM-Spatial reaches 95.00\% on static relative comparisons but only 50.55\% on head rotation, against a 50.00\% random baseline for the latter. These findings show that spatial perception, motion reasoning, and inference configuration each affect performance.

\begin{table}[tp]
\caption{Comparison of spatial audio benchmarks. \emph{Paired} denotes the same question and scene with and without room reflections. Dashes denote unreported features.}
\label{tab:related-designs}
\centering
\small
\newcommand{\yes}{\textcolor[rgb]{0.00,0.31,0.26}{\ensuremath{\checkmark}}}
\newcommand{\nd}{\textcolor[gray]{0.48}{--}}
\setlength{\tabcolsep}{1.4pt}
\renewcommand{\arraystretch}{1.13}
\begin{tabular*}{\textwidth}{@{\extracolsep{\fill}}ll ccc cccc cc@{}}
\toprule
 & & \multicolumn{3}{c}{Acoustic conditions} & \multicolumn{4}{c}{Motion tasks} & \multicolumn{2}{c}{Motion reasoning}\\
\cmidrule(lr){3-5}\cmidrule(lr){6-9}\cmidrule(l){10-11}
Benchmark & \shortstack[l]{Audio\\format} & \shortstack{Direct\\path} & Reverberant & Paired & \shortstack{Source\\motion} & \shortstack{Listener\\turn} & \shortstack{Listener\\translation} & \shortstack{Joint\\motion} & \shortstack{Fixed-source\\consistency} & \shortstack{Compatible\\motions}\\
\midrule
SpatialSoundQA~\citeyearpar{bat} & Binaural & \nd & \yes & \nd & \nd & \nd & \nd & \nd & \nd & \nd\\
MMAU-Pro~\citeyearpar{mmau-pro} & Binaural & \nd & \yes & \nd & \nd & \nd & \nd & \nd & \nd & \nd\\
STAR-Bench~(\hyperlink{cite.starbench}{2026}) & Binaural & \nd & \yes & \nd & \yes & \nd & \nd & \nd & \nd & \nd\\
AudioMotionBench~\citeyearpar{audiomotionbench} & Binaural & \yes & \nd & \nd & \yes & \nd & \nd & \nd & \nd & \nd\\
ST-AudioQA~\citeyearpar{Spatio-Temporal} & FOA & \nd & \yes & \nd & \yes & \nd & \nd & \nd & \nd & \nd\\
MASU~\citeyearpar{masu} & FOA & \nd & \yes & \nd & \nd & \nd & \nd & \nd & \nd & \nd\\
SpheraQA~\citeyearpar{spheraaudio} & FOA & \yes & \yes & \nd & \yes & \nd & \nd & \nd & \nd & \nd\\
OmniEchoBench~(\hyperlink{cite.omniecho}{2026}) & FOA & \nd & \yes & \nd & \yes & \yes & \nd & \nd & \nd & \nd\\
\midrule
\textbf{MovingListenerBench} & \shortstack[l]{Binaural\\or FOA} & \yes & \yes & \yes & \yes & \yes & \yes & \yes & \yes & \yes\\
\bottomrule
\end{tabular*}
\end{table}

\section{Related Work}
\label{sec:related}

\paragraph{Spatial audio-language models.}
General-purpose LALMs support broad audio understanding and reasoning across speech, music, and environmental sounds~\citep{listen-Think,salmonn,AudioFlamingo,AudioFlamingo2,Qwen2-Audio,Kimi-Audio,Gama,Gemini2.5,SLAM-LLM}. Reinforcement learning has further been used to control when and how such a model reasons~\citep{AudioThinker}. Spatial audio-language modeling additionally requires representing source direction and distance. For binaural audio, BAT and OWL connect spatial encoders with language models, while DSpAST learns disentangled representations of sound events, direction, and distance~\citep{bat,Owl,Dspast}. SAIL binds acoustic content to source locations in mixtures~\citep{SAIL}. AURA and MiDashengLM-Spatial investigate integrating spatial capabilities with general audio understanding~\citep{aura,midasheng}. For FOA inputs, Spatial-Omni introduces spatial tokens into existing LALMs, ST-AudioLM models time-varying source trajectories, and JAEGER learns directional audio representations~\citep{spatialomni,Spatio-Temporal,jaeger}. Hear You Are combines spatial sound and vision for spatial reasoning~\citep{Hearyouare}, and SPUR adds spatial understanding to an existing LALM as a plug-in module~\citep{spur}. These systems are developed and evaluated primarily on locating a source, with limited attention to how the listener's own rotation and translation change what is heard. MovingListenerBench evaluates these systems under listener motion.

\paragraph{Sound source perception and reasoning.}
MMAU and MMAU-Pro evaluate reasoning across speech, music, and environmental sounds, with MMAU-Pro also covering spatial relations and multi-clip comparisons~\citep{mmau,mmau-pro}. SpatialSoundQA evaluates source identity, direction, distance, and spatial relations in binaural scenes~\citep{bat}. Temporal benchmarks extend this setting to changes in the scene. STAR-Bench evaluates source trajectories and event ordering~\citep{starbench}, and TREA evaluates temporal reasoning over audio events~\citep{trea}. AudioMotionBench evaluates the identification and verification of a single source's trajectory with a fixed listener~\citep{audiomotionbench}. ST-AudioQA and Sonic-Bench query a source's spatial state at specified times or over intervals in FOA~\citep{Spatio-Temporal,sonicworld}. WearVox evaluates multichannel egocentric recordings in a voice-assistant setting~\citep{wearvox}. These benchmarks primarily assess source localization and tracking. MovingListenerBench extends the evaluation to the effects of listener motion and to the combinations of movements that can explain a spatial change.

\paragraph{Listener motion and spatial reasoning.}
Head movements help human listeners resolve front--back ambiguity~\citep{wightman1999resolution}, and binaural localization models have used head rotation and walking to estimate source direction and distance~\citep{krause2024moving}. Egomotion has also been used as a supervision signal for learning sound localization~\citep{minegomotion}. MASU introduces questions about hypothetical listener turns~\citep{masu}. SpheraQA evaluates source trajectories and asks how far to turn toward a source or which source would be closer to straight ahead after a specified turn~\citep{spheraaudio}. Its evaluation combines simulated scenes with real recordings. The hypothetical-turn questions use the initial scene and a requested or specified rotation. OmniEchoBench studies camera rotation with audiovisual input and listener translation through sound-guided navigation; its published QA taxonomy contains no listener-translation task~\citep{omniecho}. Table~\ref{tab:related-designs} compares these benchmark designs. MovingListenerBench also presents observations from different listener poses or along a continuous trajectory. Its tasks include recovering listener translation, matching a post-action recording, testing whether a fixed source explains the observations, and selecting all compatible motions. The same questions are evaluated with and without room reflections in both audio formats.

\begin{figure}[tp]
\centering
\includegraphics[width=\textwidth]{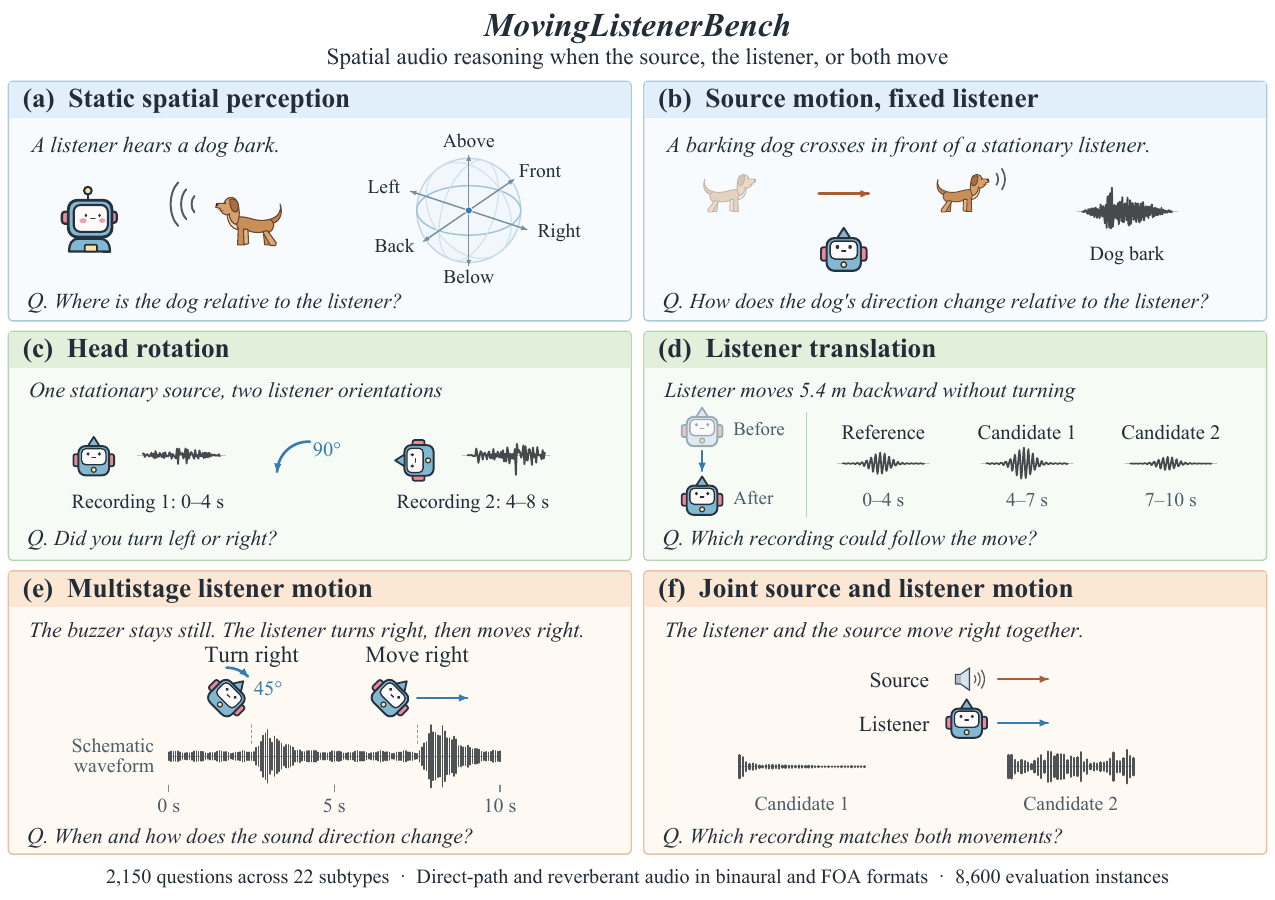}
\caption{Six task families in MovingListenerBench: static perception, source motion, head rotation, listener translation, multistage listener motion, and joint source and listener motion.}
\label{fig:overview}
\end{figure}

\section{Benchmark Construction}
\label{sec:construction}

MovingListenerBench evaluates spatial audio perception and reasoning in LALMs, focusing on how source and listener motion affect what is heard. Figure~\ref{fig:overview} illustrates its 6 task families: static spatial perception, source motion with a fixed listener, head rotation, listener translation, multistage listener motion, and joint source and listener motion. The benchmark contains 2,150 questions across 22 subtypes, using recordings from stationary poses or continuous motion trajectories. Each question has four paired audio versions: direct-path and reverberant recordings in binaural and FOA formats, yielding 8,600 question--audio pairs.

\subsection{Task design}
\label{sec:task-design}

\paragraph{Static spatial perception and source motion.}
Static questions assess source direction, distance, and spatial relations from a fixed listener pose. Source-motion questions extend this evaluation to changes in source direction and distance while the listener remains stationary. These tasks measure whether a model can hear source direction, distance, and their changes, and serve as a perception baseline for the reasoning tasks that follow. Let \(\mathbf{s}_i\) and \(\boldsymbol{\ell}_i\) be the source position and the listener's head center in room coordinates, and let \(\mathbf{R}_i\) map listener coordinates into the room frame. Listener axes point forward (\(x\)), left (\(y\)), and up (\(z\)). The index \(i\) denotes a pose; endpoint comparisons use \(i=1,2\), and continuous recordings follow a pose trajectory indexed by time \(t\). In the listener's frame, the source position, range, and direction are, respectively,
\begin{equation}
    \mathbf{u}_i=\mathbf{R}_i^\top(\mathbf{s}_i-\boldsymbol{\ell}_i),
    \qquad
    r_i=\|\mathbf{u}_i\|,
    \qquad
    \mathbf{d}_i=\mathbf{u}_i/r_i.
    \label{eq:relative}
\end{equation}
The azimuth \(\phi_i=\operatorname{atan2}(d_{i,y},d_{i,x})\) is positive to the left, and the elevation is \(\theta_i=\arcsin d_{i,z}\). Reference answers map these directions and ranges to categorical labels: left or right, front or back, above, ear level, or below, and closer, farther, or equal range. Appendix~\ref{app:labels} specifies the label boundaries and admission thresholds.

\paragraph{Head rotation and listener translation.}
A stationary source can produce changing spatial cues when the listener turns or changes position. These tasks ask models to infer a movement direction, match a recording to a stated action, or judge whether a stationary source could explain the recordings. Turning changes \(\mathbf{R}_i\), while translation changes \(\boldsymbol{\ell}_i\). Inverting Eq.~\eqref{eq:relative} locates the source at \(\mathbf{s}_1=\boldsymbol{\ell}_1+\mathbf{R}_1\mathbf{u}_1\). If the source does not move, \(\mathbf{s}_2=\mathbf{s}_1\), and Eq.~\eqref{eq:relative} at the second pose gives the predicted relative position
\begin{equation}
    \hat{\mathbf{u}}_{2}
    =\mathbf{R}_2^\top(\mathbf{s}_1-\boldsymbol{\ell}_2)
    =\mathbf{R}_2^\top
      \left[\mathbf{R}_1\mathbf{u}_1
      -(\boldsymbol{\ell}_2-\boldsymbol{\ell}_1)\right].
    \label{eq:fixed-source}
\end{equation}
Head turns are yaw rotations, \(\mathbf{R}_2=\mathbf{R}_1\mathbf{R}_z(\Delta\psi)\) with \(\Delta\psi>0\) to the left, and translations keep the orientation, \(\mathbf{R}_2=\mathbf{R}_1\). The two pure actions give
\begin{equation}
    \hat{\mathbf{u}}_{2}=\mathbf{R}_z(\Delta\psi)^\top\mathbf{u}_1
    \quad\text{(turn)},
    \qquad
    \hat{\mathbf{u}}_{2}=\mathbf{u}_1-\Delta\boldsymbol{\ell},
    \quad
    \Delta\boldsymbol{\ell}=\mathbf{R}_1^\top(\boldsymbol{\ell}_2-\boldsymbol{\ell}_1)
    \quad\text{(translation)}.
    \label{eq:pure-actions}
\end{equation}
A turn changes the azimuth by \(-\Delta\psi\), so a frontal source ends on the right after a leftward turn. After a leftward translation without turning, a frontal source lies ahead and to the right. Reference answers follow from comparing the labels of \(\hat{\mathbf{u}}_2\) with those heard in the recordings.

\paragraph{Multistage listener motion.}
Multistage tasks extend single-action reasoning to successive listener actions, including combinations of rotation and translation. They ask about action order, change timing, recording--timeline matching, and directional reversals. For example, two successive actions with a stationary source pass through initial, intermediate, and final poses \(1,2,3\). Applying Eq.~\eqref{eq:fixed-source} to the second action, starting from the first action's prediction \(\hat{\mathbf{u}}_2\), gives
\begin{equation}
    \begin{aligned}
        \hat{\mathbf{u}}_{3}
        &=\mathbf{R}_3^{\top}
          \left[\mathbf{R}_2\hat{\mathbf{u}}_2
          -(\boldsymbol{\ell}_3-\boldsymbol{\ell}_2)\right]
        =\mathbf{R}_3^{\top}(\mathbf{s}_1-\boldsymbol{\ell}_3)\\
        &=\mathbf{R}_3^{\top}
          \left[\mathbf{R}_1\mathbf{u}_1
          -(\boldsymbol{\ell}_3-\boldsymbol{\ell}_1)\right],
    \end{aligned}
    \label{eq:multistage}
\end{equation}
where Eq.~\eqref{eq:fixed-source} gives \(\mathbf{R}_2\hat{\mathbf{u}}_2=\mathbf{s}_1-\boldsymbol{\ell}_2\). The final prediction therefore depends only on the initial and final poses. Continuous recordings additionally reveal the intermediate changes and their timing, which distinguish action sequences that share the same starting and ending spatial states. Both turns and translations shift a stationary source opposite to the listener's motion (Eq.~\eqref{eq:pure-actions}), so each reversal of a continuous turn or translation also reverses the direction in which the source is heard to move. Continuous head-motion cues likewise help human listeners resolve front--back ambiguity~\citep{wightman1999resolution,mcanally2014headmovement}.

\begin{figure}[tp]
\centering
\includegraphics[width=\textwidth]{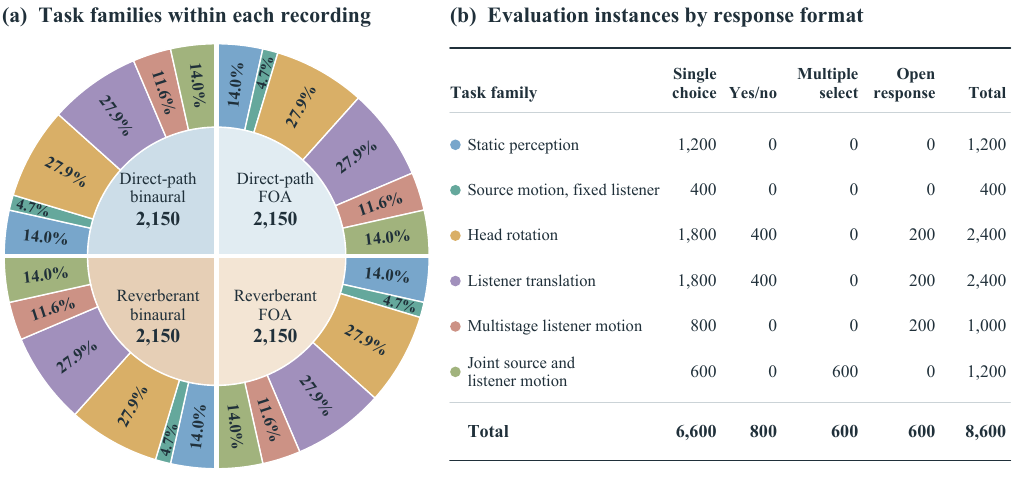}
\caption{Benchmark composition. In (a), each direct-path or reverberant version, in binaural or FOA format, contains the same 2,150 questions across the six families in (b). Outer sectors show family proportions using the table's colors and row order. Panel (b) counts all 8,600 question--audio pairs by task family and response format: single choice, yes/no, multiple select, and open-ended.}
\label{fig:inventory}
\end{figure}

\paragraph{Joint source and listener motion.}
When source and listener motion are both possible, heard directional changes may admit several explanations. This family includes matching recordings to joint movements, comparing source motion with listener rotation, and selecting all compatible candidate motions. The relative position at time \(t\) is \(\mathbf{u}(t)=\mathbf{R}(t)^\top[\mathbf{s}(t)-\boldsymbol{\ell}(t)]\). With a fixed orientation, moving the source by some displacement and moving the listener by the opposite displacement give the same \(\mathbf{u}(t)\). With a fixed listener position, orbiting the source around the listener by some angle and turning the head by the same angle in the opposite direction also give the same \(\mathbf{u}(t)\). At each pose, identical relative geometry gives the same idealized direct response in Eq.~\eqref{eq:direct-response}. In a reverberant room, however, the same relative geometry can still produce different recordings, because reflections also depend on where the source and listener are in the room (Appendix~\ref{app:reflection}).

The six families progress from localizing and tracking a source, to relating heard changes to the listener's own turns and steps, to composing successive actions and separating source motion from listener motion. Figure~\ref{fig:inventory} summarizes the question distribution and response formats across the six families. Figures~\ref{fig:task-taxonomy} and~\ref{fig:question-examples} in Appendix~\ref{app:inventory} list the 22 subtypes and give examples. The benchmark is diverse in audio format and response type. Each scene is rendered in binaural and FOA formats, with and without room reflections. Questions take four response formats: 1,650 single-choice questions with two to four options, 200 yes/no questions, 150 multiple-select questions, and 150 open-ended explanations scored with a rubric.

\begin{figure}[tp]
\centering
\includegraphics[width=\textwidth]{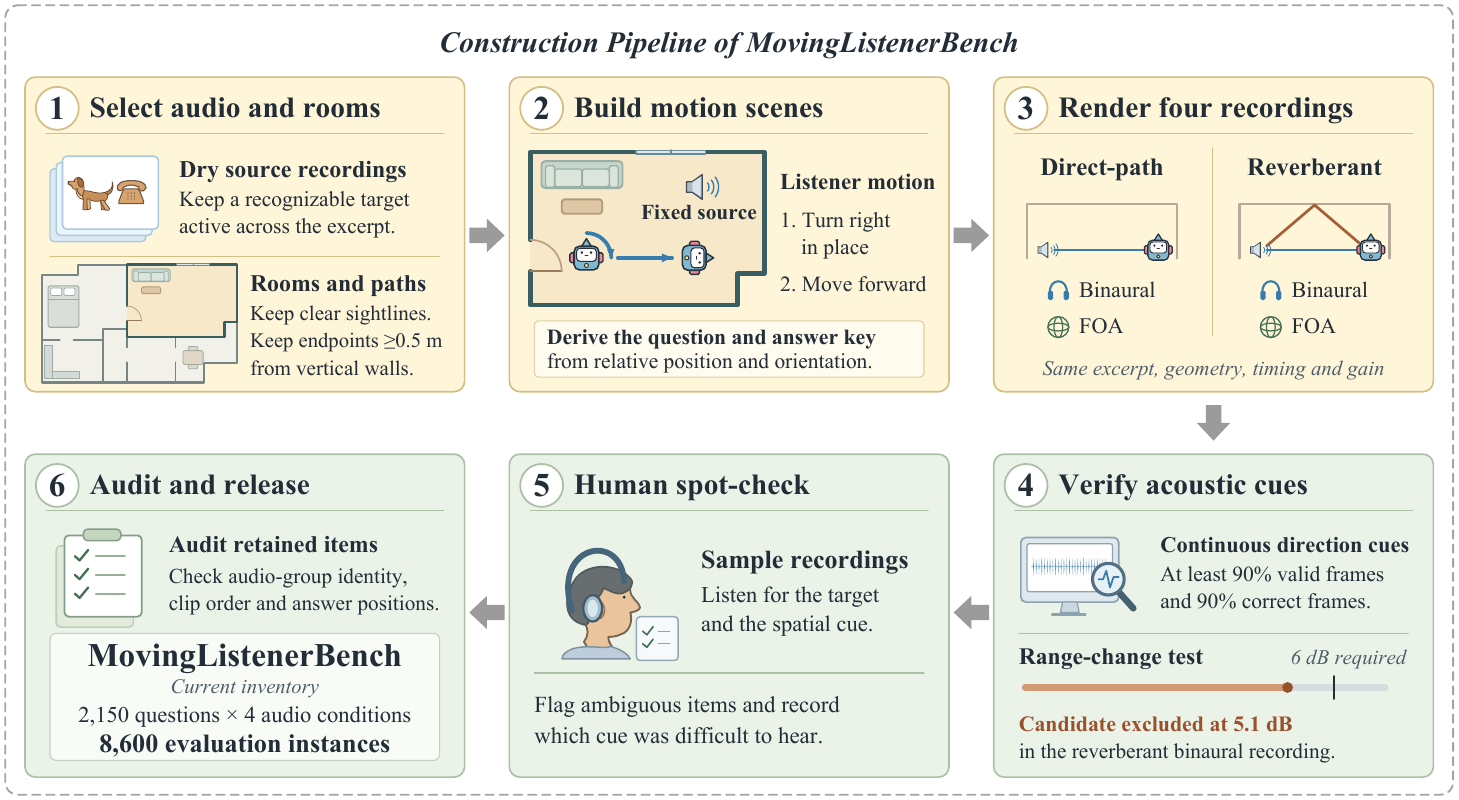}
\caption{Construction of MovingListenerBench, from source and room selection to acoustic verification and release.}
\label{fig:pipeline}
\end{figure}

\subsection{Construction pipeline of MovingListenerBench}
\label{sec:pipeline}

Real spatial recordings are available, including the LOCATA and STARSS23 material used by SpheraQA and the real-scene FOA recordings of OmniEchoBench~\citep{spheraaudio,omniecho}. They rarely capture binaural and FOA versions of the same moment, however, and recordings made under controlled listener rotation and translation remain scarce. We therefore simulate every item. Simulation lets the four versions of a scene share one excerpt, geometry, timing and gain, and makes each listener pose exact and repeatable. Figure~\ref{fig:pipeline} outlines the construction pipeline. This section details source and scene selection, motion scene construction, the rendering of the four recordings, and acoustic cue verification.

\paragraph{Source and scene selection.}
Each item simulates a single target source in a reconstructed Matterport3D scene~\citep{Matterport3d}. Source excerpts came from EARS anechoic speech~\citep{ears}, RWCP object sounds~\citep{rwcp}, Freesound~\citep{freesound}, or Wikimedia Commons. The last two are field recordings that retain their own room acoustics; each excerpt is treated as the dry input to the renderer. We selected excerpts in which one identifiable target remained audible throughout, so that a spatial change could not be confused with the target stopping or being replaced. During source selection, early listening feedback flagged clips labelled as trains in which speech dominated. An interim registry records 148 excluded source recordings. We used the original recording ID to check crops and resampled copies against development and calibration material. Within each room, we required an unobstructed direct path between the source and the listener, and kept both at least 0.5\,m horizontally from vertical walls at each static pose and along the full motion path.

\paragraph{Motion scene construction.}
Placing the source and the listener trajectory in a selected room fixes the relative positions and orientations, from which the question and its answer key follow through the labels of Section~\ref{sec:task-design}. The motion also determines how the scene is recorded. For head-turn and translation comparisons, we rendered the initial and final poses separately, so the model hears stationary recordings at the two endpoints. A translation-matching question, for example, supplies a 4\,s reference followed by two 3\,s candidate recordings. In multistage tasks the source plays throughout the listener's trajectory, so the timing of a change can distinguish paths with identical endpoints.

\paragraph{Rendering of four recordings.}
We used SoundSpaces~2.0~\citep{Soundspaces} in Habitat-Sim to generate both binaural and FOA responses, following AudioWorldSim's~\citep{AudioWorldSim} binaural pipeline and its continuous-motion composition. We rendered each scene in both formats with and without room reflections, keeping the source excerpt, source and listener poses, timing, and gain fixed across the four versions. At a fixed pose \(i\), let \(a_i(t)\) be the dry excerpt, \(m\) an output channel, and \(\mathcal{G}\) the room geometry and materials. For stationary endpoint recordings, the following idealized impulse response model separates the direct sound from room reflections~\citep{allen1979image}.
\begin{subequations}\label{eq:room-response}\renewcommand*{\theHequation}{roomresponse.\alph{equation}}
\begin{align}
    y_{m,i}^{(q)}(t)
    &=\bigl(a_i*h_{m,i}^{(q)}\bigr)(t),
      \qquad q\in\{\mathrm{dir},\mathrm{rev}\}, \label{eq:room-convolution}\\
    h_{m,i}^{\mathrm{dir}}(\tau)
    &=h_m^{\mathrm{dir}}(\tau;\mathbf{u}_i), \label{eq:direct-response}\\
    h_{m,i}^{\mathrm{rev}}(\tau)
    &=h_{m,i}^{\mathrm{dir}}(\tau)
      +h_m^{\mathrm{refl}}(\tau;\mathbf{s}_i,\boldsymbol{\ell}_i,\mathbf{R}_i,\mathcal{G}).
      \label{eq:reflected-response}
\end{align}
\end{subequations}
Equation~\eqref{eq:room-convolution} renders a channel as the excerpt convolved with an impulse response, where \(*\) denotes convolution and \(q\) selects the direct-path condition \(\mathrm{dir}\) or the reverberant condition \(\mathrm{rev}\). For an unobstructed omnidirectional source in a homogeneous medium, with fixed receiver characteristics, the direct response depends only on the relative position \(\mathbf{u}_i\) (Eq.~\eqref{eq:direct-response}). The reverberant response adds reflections (Eq.~\eqref{eq:reflected-response}) that depend on the absolute source and listener poses and on the room itself, and these reflections can alter the directional and distance cues a question relies on~\citep{hartmann1983rooms}. For continuous recordings, we computed the responses in Eq.~\eqref{eq:room-response} at successive poses along the trajectory and interpolated between them. Appendix~\ref{app:simulation} describes the interpolation procedure.

The channel index \(m\) runs over the FOA channels \((W,Y,Z,X)\) or the ears \(\{L,R\}\). The two formats expose direction differently. Binaural ear responses encode it implicitly in interaural timing, level, and spectral cues, whereas FOA encodes it explicitly in its channel gains. In ACN/SN3D order, the direct-path FOA channels are
\begin{equation}
    \bigl(W_i^{\mathrm{dir}}(t),Y_i^{\mathrm{dir}}(t),Z_i^{\mathrm{dir}}(t),X_i^{\mathrm{dir}}(t)\bigr)
    =p_i(t)\,(1,d_{i,y},d_{i,z},d_{i,x}),
    \qquad
    p_i(t)=\frac{r_0}{r_i}\,a_i\!\left(t-\frac{r_i}{c}\right),
    \label{eq:foa-direct}
\end{equation}
where \(p_i\) is the direct pressure with spherical spreading and propagation delay, \(c\) is the speed of sound, and \(r_0=1\)\,m. A source directly ahead gives \((p_i,0,0,p_i)\), and a source directly to the left gives \((p_i,p_i,0,0)\). Dividing the first-order channels by \(W\) cancels \(p_i\), so \((X/W,Y/W,Z/W)=(d_{i,x},d_{i,y},d_{i,z})\). Direction can thus be read from channel ratios regardless of the excerpt or its level. Range enters only through the level and delay of \(p_i\), so a single recording cannot separate a distant source from a quiet one. For a pure turn with a fixed source, Eq.~\eqref{eq:pure-actions} rotates \(\mathbf{d}\) about the vertical axis, so the ratios \(X/W\) and \(Y/W\) rotate with the azimuth while \(Z/W\) is unchanged:
\begin{equation}
    \begin{bmatrix} X_2^{\mathrm{dir}}/W_2^{\mathrm{dir}} \\ Y_2^{\mathrm{dir}}/W_2^{\mathrm{dir}} \end{bmatrix}
    =
    \begin{bmatrix} \cos\Delta\psi & \sin\Delta\psi \\ -\sin\Delta\psi & \cos\Delta\psi \end{bmatrix}
    \begin{bmatrix} X_1^{\mathrm{dir}}/W_1^{\mathrm{dir}} \\ Y_1^{\mathrm{dir}}/W_1^{\mathrm{dir}} \end{bmatrix}.
    \label{eq:foa-rotation}
\end{equation}
In direct-path FOA, the effect of a turn is therefore a known rotation of the normalized first-order components, which holds even though the two endpoints play different excerpts. In binaural audio, a turn changes the head-related filtering, and its effect must be inferred from interaural and spectral cues; front and back positions give similar interaural differences and are separated mainly by spectral cues~\citep{wightman1999resolution}.

\paragraph{Spatial cue verification.}
We verified that the rendered audio preserved the directional or distance cues needed to answer each question. An item was retained only when every required recording passed the corresponding acoustic checks. For continuous changes in direction, we measured cue coverage and agreement between audio-derived direction estimates and the geometric labels on the queried axis, requiring at least \(90\%\) of frames to be valid and at least \(90\%\) to agree. For endpoint translation-direction items, every analysis window at each pose had to return the correct label. For range comparisons, we corrected for dry-source level changes and required a level change of at least 6\,dB in the expected direction; one candidate was excluded at 5.1\,dB in its reverberant binaural recording. We retained 69 closer, 69 farther, and two equal-range items. For multiple-select questions, we rendered each distinct source and listener motion and checked it against the property specified in the prompt. Checks ran on both the files supplied to models and their masters. Appendix~\ref{app:labels} specifies the validity margins and admission thresholds.
\subsection{Data statistics and answer balancing}

The 2,150 English questions share 2,050 audio groups from 51 Matterport3D scenes and 225 source recording IDs. One hundred groups each supply audio for both a yes/no question and an open-ended explanation. Rendering each group four ways produces 8,200 files and 8,600 question--audio pairs. Complete inputs last four to ten seconds, including all reference and candidate recordings. Of the 2,150 questions, 1,717 use RWCP, 213 use Freesound, 149 use EARS, and 71 use Wikimedia Commons.

We balanced spatial labels and answer positions. In static left/right judgments, each of ten azimuths from \(\pm45^\circ\) to \(\pm135^\circ\) appears eight times, and the 60 continuous direction questions divide equally across the lateral, front--back, and vertical axes. The correct letter appears 525 times in each position on binary single-choice questions, 144/143/143 times on ternary questions, and 43/43/42/42 times on four-way questions. Each letter is correct 75 times across the 150 multiple-select items. In matched sets of translation-matching questions, a reference recording can place the source on either side of the movement axis, and each reference is paired with both candidate orders. Each recording is then correct in as many questions as it is wrong, so the answer cannot be read from any single recording and requires comparing the reference with the candidates.

\subsection{Evaluation metrics}
\label{sec:scoring}

Closed-set accuracy is the exact-match accuracy on the 2,000 single-choice, yes/no, and multiple-select questions, computed for each acoustic condition and audio format. Multiple-select answers receive credit only for the complete correct option set. A common parser uses the public prompt to recover a letter, option text, selected set, or explicit yes/no from the model's response. An unresolved response earns zero and stays in the denominator. Uniform random selection gives \(1/K\) on a \(K\)-way single-choice item and \(1/2\) on a yes/no question. For multiple selection we assume a uniform choice among nonempty subsets, giving \(1/(2^K-1)\). Averaging these probabilities over the answer-selection questions gives \(41.04\%\). Knowledge of the number of correct options or of label frequencies can raise the baseline for particular subtypes (Appendix~\ref{app:label-balance}).

The 150 open-ended questions require written explanations. Each is worth up to eight points, so each condition offers 1,200 points. Each response is divided into scoring units. GPT-6.1 Sol~\citep{gpt61sol}, used as the judge model, assigns each unit zero, one, or two points and records the supporting text from the response. Compensation questions have five units: the observations in the two recordings, the prediction for a fixed source, the comparison of that prediction with the second observation, and the explanation. Credit for each conclusion is capped by the credit earned for the evidence it requires. Temporal descriptions are scored stage by stage, with one unit for the spatial change and one for its timing, and a stage's timing credit cannot exceed its spatial credit. When a question asks for start and end times, code scores the time boundaries that the judge model extracts from the response. When the question supplies the stage intervals, the judge model checks whether each description is assigned to the correct stage. Code then applies the dependency caps and computes the final score. Unless marked raw, reported open-ended scores are these capped scores. Table~\ref{tab:free-response-results} reports them for the three open-ended tasks. Appendix~\ref{app:rubric} gives the scoring equations, a scored response, and the corresponding raw scores. A separate validation on 120 open-ended answers found 96.6\% agreement on scoring units between the judge model and four human raters, compared with 97.9\% among raters; Appendix~\ref{app:judge-agreement} gives details.

\section{Results}
\label{sec:results}

\subsection{Evaluation setup}
We evaluate 19 audio-language models. We access Qwen3.8-Omni-Flash, Gemini 3.8 Flash, and GPT-audio-1.5 through APIs and run the remaining models with their released implementations. Qwen3.8-Omni-Flash is evaluated with reasoning disabled and with low and medium reasoning, giving 21 configurations in total. The three named models and five general audio baselines receive all four audio conditions; the specialized spatial audio models receive direct-path and reverberant recordings in their supported format. Each combination of audio format and acoustic condition contains 2,000 closed-set questions---1,650 single-choice, 200 yes/no, and 150 multiple-select questions---and 150 open-ended questions: 50 head-turn explanations, 50 translation explanations, and 50 multistage descriptions.

\begin{table}[!tp]
\centering
\caption{Closed-set accuracy (\%) across the six MovingListenerBench task families. D/R denote direct-path/reverberant audio. The random-selection row applies to both input formats. The six families contain 300, 100, 550, 550, 200, and 300 questions.}
\label{tab:profiles}
\fontsize{9}{10.7}\selectfont
\setlength{\tabcolsep}{2.2pt}
\resizebox{\textwidth}{!}{%
\begin{tabular}{@{}lrrrrrrr@{}}
\toprule
Model & \shortstack{Static\\perception\\D / R} & \shortstack{Source\\motion\\D / R} & \shortstack{Head\\rotation\\D / R} & \shortstack{Listener\\translation\\D / R} & \shortstack{Multistage\\motion\\D / R} & \shortstack{Joint\\motion\\D / R} & \shortstack{Overall\\D / R}\\
\midrule
Random selection & 42.2 / 42.2 & 33.3 / 33.3 & 50.0 / 50.0 & 38.0 / 38.0 & 45.8 / 45.8 & 28.3 / 28.3 & 41.0 / 41.0\\
\midrule
\rowcolor{tablegroup}
\multicolumn{8}{c}{\rule{0pt}{2.3ex}\textbf{FOA input}}\\
Qwen3.8-Omni-Flash & \textbf{96.0} / \textbf{90.3} & \textbf{88.0} / \textbf{99.0} & 50.2 / 50.9 & 49.6 / 51.8 & 47.5 / 47.0 & 30.3 / 31.0 & 55.6 / 56.1\\
Qwen3.8-Omni-Flash (low) & 95.3 / 85.3 & 77.0 / 77.0 & 79.5 / 68.2 & 74.9 / 68.5 & \textbf{68.0} / \textbf{64.0} & 80.7 / 73.0 & 79.5 / 71.6\\
Qwen3.8-Omni-Flash (medium) & 91.7 / 85.7 & 79.0 / 75.0 & \textbf{82.7} / \textbf{70.7} & \textbf{78.9} / \textbf{70.4} & 59.0 / 62.0 & \textbf{84.0} / \textbf{76.3} & \textbf{80.7} / \textbf{73.1}\\
Gemini 3.8 Flash & 46.3 / 37.3 & 37.0 / 37.0 & 50.5 / 52.4 & 45.1 / 47.8 & 42.0 / 44.5 & 52.7 / 53.0 & 47.2 / 47.4\\
GPT-audio-1.5 & 25.7 / 28.0 & 20.0 / 22.0 & 30.0 / 30.5 & 25.6 / 26.4 & 46.0 / 42.0 & 24.3 / 22.0 & 28.4 / 28.5\\
\addlinespace[2pt]
Spatial-Omni SO-7B-MIX & 74.0 / 68.3 & 45.0 / 39.0 & 51.3 / 51.5 & 41.6 / 42.4 & 46.0 / 46.0 & 24.7 / 25.7 & 47.2 / 46.5\\
Spatial-Omni SO-30B & 83.0 / 78.7 & 43.0 / 42.0 & 52.2 / 51.3 & 29.8 / 33.6 & 46.0 / 44.0 & 28.7 / 26.7 & 46.1 / 45.7\\
Spatial-Omni SO-7B & 74.7 / 73.0 & 39.0 / 39.0 & 48.9 / 48.4 & 38.4 / 38.7 & 45.0 / 48.0 & 23.0 / 25.7 & 45.1 / 45.5\\
Spatial-Omni SO-AF3 & 54.7 / 56.3 & 36.0 / 38.0 & 46.0 / 48.9 & 42.2 / 44.0 & 46.0 / 47.5 & 25.3 / 24.7 & 42.7 / 44.4\\
Spatial-Omni SO-4B & 40.3 / 42.7 & 33.0 / 35.0 & 50.7 / 49.1 & 40.9 / 37.8 & 49.0 / 44.5 & 27.0 / 29.7 & 41.9 / 41.0\\
JAEGER (audio-only, Neural IV) & 29.3 / 29.7 & 28.0 / 27.0 & 50.5 / 50.2 & 43.6 / 42.2 & 44.0 / 45.0 & 25.7 / 26.0 & 40.0 / 39.6\\
ST-AudioLM & 53.0 / 49.3 & 10.0 / 11.0 & 49.5 / 44.7 & 32.0 / 25.5 & 14.0 / 11.0 & 20.7 / 18.0 & 35.4 / 31.1\\
\addlinespace[2pt]
Qwen2.5-Omni-7B & 42.0 / 42.3 & 34.0 / 33.0 & 50.9 / 50.4 & 42.2 / 42.2 & 43.0 / 46.5 & 25.3 / 26.3 & 41.7 / 42.1\\
Audio Flamingo 3 & 37.0 / 39.3 & 34.0 / 34.0 & 48.4 / 51.1 & 40.9 / 38.9 & 46.0 / 48.0 & 26.3 / 26.7 & 40.4 / 41.2\\
Phi-4-multimodal-instruct & 42.7 / 44.3 & 30.0 / 32.0 & 49.5 / 49.1 & 42.0 / 40.5 & 44.5 / 47.0 & 24.0 / 25.3 & 41.1 / 41.4\\
MiDashengLM-7B-1021-BF16 & 39.0 / 41.7 & 32.0 / 37.0 & 50.2 / 50.0 & 42.2 / 42.4 & 44.5 / 46.5 & 24.7 / 24.7 & 41.0 / 41.9\\
Qwen3-Omni-30B-A3B-Instruct & 43.7 / 42.7 & 46.0 / 45.0 & 46.5 / 48.4 & 37.1 / 38.7 & 45.0 / 44.5 & 25.0 / 24.0 & 40.1 / 40.7\\
\midrule
\rowcolor{tablegroup}
\multicolumn{8}{c}{\rule{0pt}{2.3ex}\textbf{Binaural input}}\\
Qwen3.8-Omni-Flash & 52.7 / 58.7 & \textbf{64.0} / 64.0 & 49.6 / 49.3 & 54.4 / 50.7 & 58.0 / \textbf{58.0} & 29.0 / 33.7 & 49.9 / 50.4\\
Qwen3.8-Omni-Flash (low) & 54.0 / 57.0 & 56.0 / 51.0 & 53.5 / \textbf{54.5} & \textbf{64.9} / \textbf{62.9} & 55.5 / 48.5 & 70.3 / 64.3 & 59.6 / 57.9\\
Qwen3.8-Omni-Flash (medium) & 55.0 / 56.7 & 56.0 / 52.0 & \textbf{56.0} / 54.4 & 62.7 / \textbf{62.9} & \textbf{59.0} / 55.5 & \textbf{78.0} / \textbf{84.0} & \textbf{61.3} / \textbf{61.5}\\
Gemini 3.8 Flash & 42.7 / 44.3 & 34.0 / 41.0 & 49.3 / 50.2 & 48.5 / 49.8 & 48.5 / 47.0 & 53.7 / 55.0 & 47.9 / 49.2\\
GPT-audio-1.5 & 27.7 / 29.0 & 22.0 / 23.0 & 28.5 / 30.9 & 27.5 / 27.3 & 44.5 / 46.0 & 26.3 / 22.0 & 29.1 / 29.4\\
\addlinespace[2pt]
AURA & 56.7 / 54.3 & 38.0 / 32.0 & 50.0 / 48.4 & 42.9 / 41.5 & 36.0 / 34.5 & 19.3 / 23.3 & 42.5 / 41.4\\
MiDashengLM-Spatial & 54.3 / \textbf{62.0} & 53.0 / \textbf{67.0} & 53.5 / 51.5 & 27.5 / 25.8 & 43.5 / 46.0 & 27.3 / 25.3 & 41.5 / 42.3\\
BAT & \textbf{68.3} / 61.0 & 0.0 / 0.0 & 28.9 / 30.4 & 9.8 / 9.3 & 0.0 / 0.0 & 0.0 / 0.0 & 20.9 / 20.1\\
OWL & 25.3 / 24.3 & 0.0 / 0.0 & 0.0 / 0.0 & 0.0 / 0.0 & 0.0 / 0.0 & 0.0 / 0.0 & 3.8 / 3.7\\
\addlinespace[2pt]
Qwen2.5-Omni-7B & 39.7 / 40.0 & 35.0 / 35.0 & 50.5 / 50.9 & 42.2 / 42.2 & 47.5 / 47.5 & 25.7 / 25.0 & 41.8 / 41.9\\
Audio Flamingo 3 & 39.7 / 41.7 & 33.0 / 35.0 & 51.1 / 49.5 & 40.4 / 38.9 & 46.5 / 45.5 & 26.3 / 26.7 & 41.4 / 40.9\\
Phi-4-multimodal-instruct & 40.3 / 40.0 & 37.0 / 35.0 & 50.7 / 50.5 & 42.9 / 42.2 & 44.5 / 44.0 & 25.7 / 26.0 & 42.0 / 41.6\\
MiDashengLM-7B-1021-BF16 & 39.0 / 40.7 & 30.0 / 36.0 & 50.0 / 50.0 & 43.1 / 42.2 & 45.0 / 43.0 & 24.0 / 23.7 & 41.1 / 41.1\\
Qwen3-Omni-30B-A3B-Instruct & 42.7 / 43.3 & 48.0 / 49.0 & 50.4 / 50.7 & 42.0 / 38.5 & 45.0 / 46.0 & 23.3 / 24.7 & 42.2 / 41.8\\
\bottomrule
\end{tabular}%
}
\end{table}

For directly supported questions, we use the model's supported prompt format and answer readout; otherwise, we provide the complete benchmark question in a single stage. This rule uses localization prompts for BAT, OWL, AURA, MiDashengLM-Spatial, and JAEGER on their supported subsets. Workflows that combine separate localization calls or feed intermediate estimates back to the model are reported only in Appendix~\ref{app:native-interfaces}. All 2,000 closed-set questions remain in the accuracy denominator; failed or unparsed answers count as incorrect. Open-ended scores use the completed benchmark-question runs with their semantic scores. Controlled-input, text-only, and human-subset comparisons retain their archived protocols.

Throughout the paper, Qwen3.8-Omni-Flash~\citep{qwen38} denotes our default run with reasoning disabled; reasoning-enabled results are marked low or medium. Gemini 3.8 Flash~\citep{gemini38} uses its default medium reasoning, and AURA \cite{aura} produces its trained visible reasoning chain. Other configurations have no dedicated reasoning mode enabled. Final-answer limits and the treatment of reasoning tokens differ, as detailed in Appendix~\ref{app:inference}. Format names refer to the submitted waveform. We enable Qwen3.8-Omni-Flash's multichannel mode for both two-channel binaural and four-channel FOA inputs, with FOA channels in WYZX order, as supported by its interface~\citep{qwenomniapi}. Google's documentation \cite{gemini38} describes a single-channel mix at the Gemini frontend. GPT-audio-1.5~\citep{gptaudio15} accepts both file formats, but its internal channel handling is unverified.

\begin{figure}[!tp]
\centering
\includegraphics[width=\linewidth,trim=0 21bp 0 0,clip]{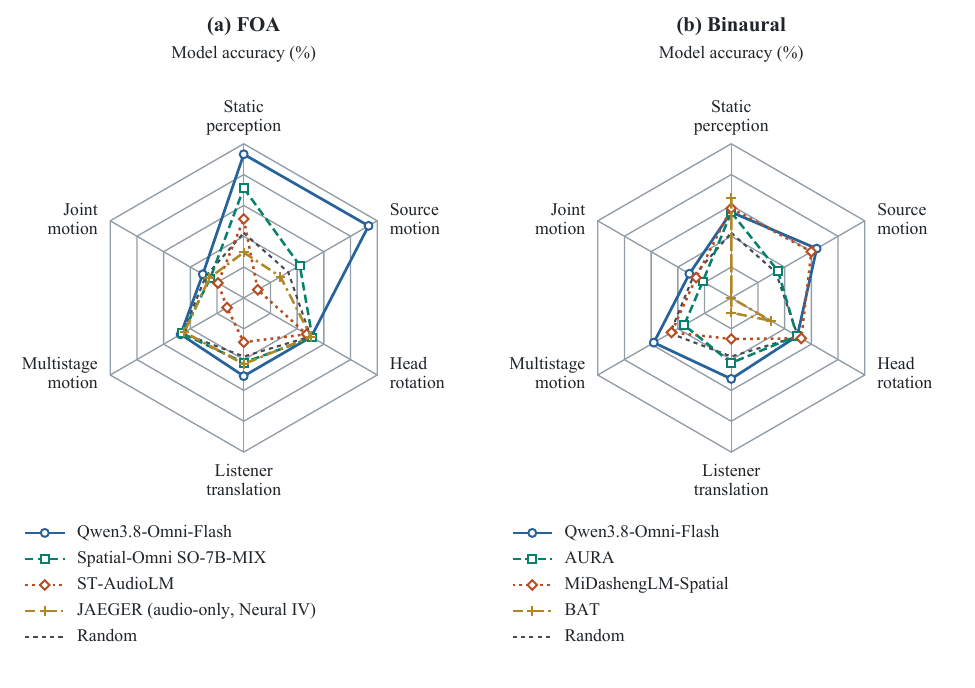}
\caption{Closed-set accuracy (\%), averaged over direct-path and reverberant conditions. The radial scale spans 0--100\% in 20-point steps; gray dashed lines denote random selection.}
\label{fig:representative-radars}
\end{figure}

\subsection{Closed-set results by task}
\paragraph{Only reasoning-enabled runs exceed chance on head rotation.}
Head rotation separates the entries most sharply, and the 72.32\% that listeners in Section~\ref{sec:human} reached on the same binaural questions shows the failures are not a property of the submitted audio. Table~\ref{tab:profiles} reports closed-set accuracy across the six task families for direct-path and reverberant recordings in both FOA and binaural formats. Each overall score weights the same 2,000 closed-set questions equally. We compare every entry with its task-specific random baseline using a one-sided exact binomial test at the 0.05 level, with 300, 100, 550, 550, 200, and 300 questions in the six families. Only Qwen3.8-Omni-Flash with reasoning exceeds its 50\% baseline, in seven of its eight setting-by-condition cells. No other row exceeds chance in either acoustic condition, including the seven specialized spatial audio models, Gemini~3.8 Flash, and the five general audio baselines in both formats. Four rows fall significantly below chance; Appendix~\ref{app:prompt-reference} attributes these scores to responses the parser could not resolve rather than to directional errors.

\paragraph{Hearing a spatial change does not imply inferring its cause.}
The dissociation appears within a single configuration and even within a single task family. On direct-path FOA, Qwen3.8-Omni-Flash scored 96.0\% on static perception and 88.0\% on source motion with a fixed listener, yet 50.2\% on head rotation. The translation family makes the dissociation explicit within a single family: the same configuration judged changes in distance with 91.43\% accuracy but identified the direction of the listener's step with only 1.76\% accuracy, far below the 25\% baseline for these four-option questions. It reversed left and right on 81 of 84 lateral trials and never selected a fore--aft option (Table~\ref{tab:translation-errors}). Reasoning recovers this subtask on the same audio and prompts, reaching 84.12\% with the medium setting (Section~\ref{sec:reasoning}), so the failure is not a limit of the acoustic frontend. Because a family-level baseline averages over subtypes with different option counts, translation scores near the 38.0\% baseline reflect the easier distance questions rather than direction inference. MiDashengLM-Spatial shows the same dissociation on binaural audio, scoring 53.0\% and 67.0\% on source motion but 27.5\% and 25.8\% on listener translation.

\begin{figure}[!tp]
\centering
\includegraphics[width=\linewidth]{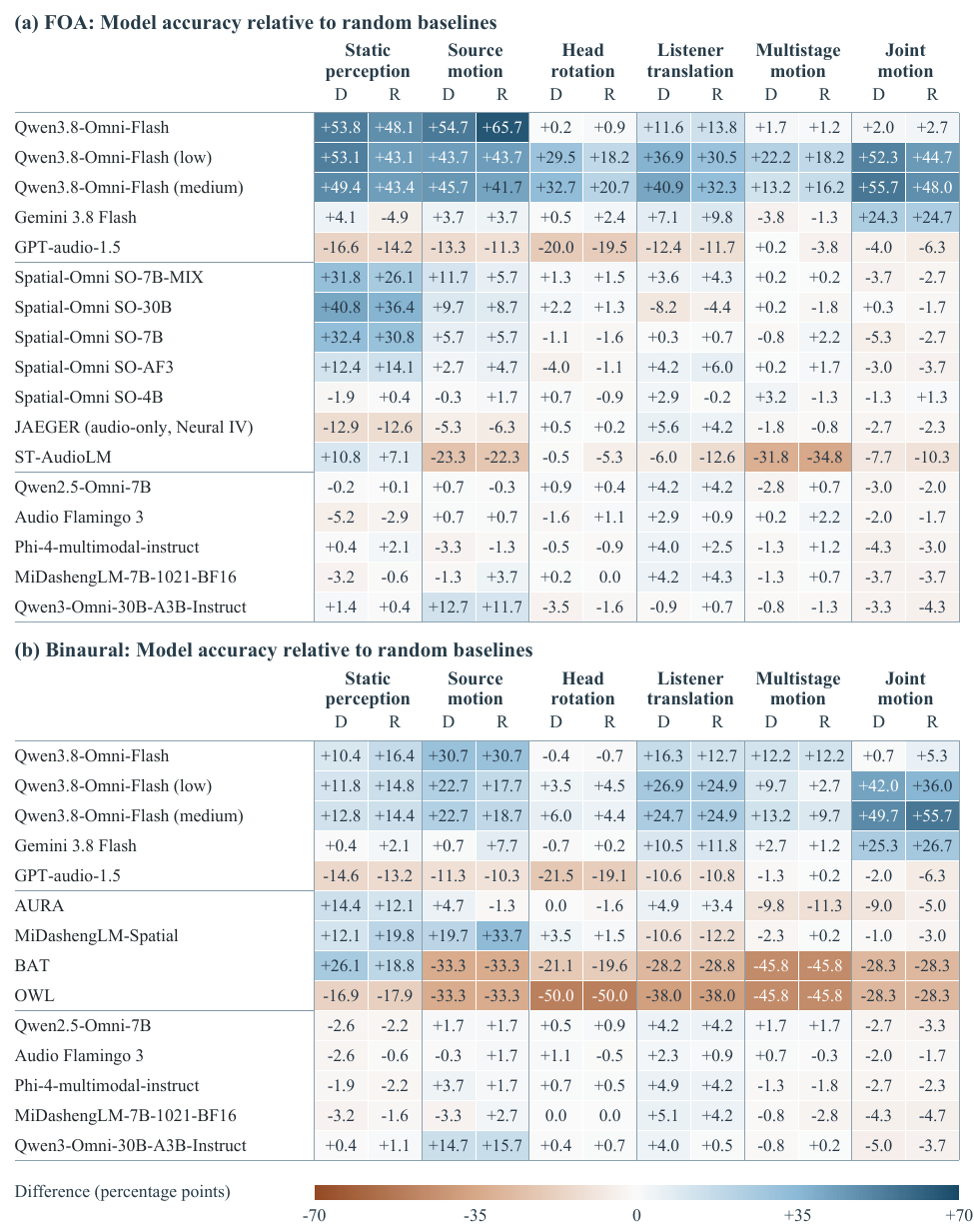}
\caption{Closed-set accuracy relative to task-specific random baselines, expressed as differences in percentage points. D/R denote direct-path/reverberant audio.}
\label{fig:task-profiles}
\end{figure}

\paragraph{Equal overall scores can hide different strengths.}
On direct-path FOA, Spatial-Omni SO-7B-MIX and Gemini~3.8 Flash both scored 47.2\%. Spatial-Omni SO-7B-MIX led by 27.7 percentage points on static perception, whereas Gemini~3.8 Flash led by 28.0 percentage points on joint motion. The two performed similarly on the two-choice joint-motion questions, and the gap came almost entirely from the multiple-select questions, where Gemini~3.8 Flash identified the complete set on 52.67\% of items and Spatial-Omni SO-7B-MIX on 1.33\% (Appendix~\ref{app:response-formats}). This subtype admits a strong audio-free baseline: choosing the most frequent compatible set for the motion axis named in the prompt yields 51.3\% (Appendix~\ref{app:label-balance}). Gemini~3.8 Flash also receives a single-channel mix at its frontend. Its joint-motion advantage therefore does not establish that it used the spatial content of the recording.

For Qwen3.8-Omni-Flash, the highest-scoring reasoning setting depended on the task. On both direct-path and reverberant FOA recordings, the low setting gave the best results on multistage listener motion. The medium setting led on head rotation, listener translation, and joint motion. Together, these three families make up 70\% of the closed-set questions. On direct-path FOA, they accounted for nearly all of the 25.1 percentage points separating the medium and default settings in overall accuracy. Qwen3.8-Omni-Flash with medium reasoning ranked first overall in all four conditions, with accuracy ranging from 61.3\% on direct-path binaural audio to 80.7\% on direct-path FOA.

Figure~\ref{fig:representative-radars} profiles four entries per format, using each task family's mean accuracy across direct-path and reverberant recordings. Each panel pairs the default Qwen3.8-Omni-Flash configuration with three specialized spatial audio models that span the range of overall scores in that format: Spatial-Omni SO-7B-MIX, ST-AudioLM, and JAEGER for FOA, and AURA, MiDashengLM-Spatial, and BAT for binaural audio. For Qwen3.8-Omni-Flash in its default configuration, the difference between formats depended on the task. Static perception accuracy was 37.5 percentage points higher with FOA than with binaural audio, but head-rotation accuracy differed by only about one percentage point. For multistage motion, the ordering reversed and binaural accuracy was 10.8 percentage points higher. In the binaural panel, Qwen3.8-Omni-Flash and MiDashengLM-Spatial performed similarly when the source moved and the listener stayed still. When the listener translated, Qwen3.8-Omni-Flash was nearly twice as accurate.

\paragraph{Closed-set accuracy relative to random baselines.}
Figure~\ref{fig:task-profiles} shows each model's accuracy minus the random baseline for the corresponding task family. Because the baseline depends on the response format and the number of options, equal accuracies carry different meanings: a score of 50\% matches random selection on head rotation but exceeds the joint-motion baseline by more than 20 percentage points. The two columns contrast directly. On direct-path FOA, the seven specialized spatial audio models span more than 50 percentage points on static perception, from $+40.8$ to $-12.9$ relative to its baseline, yet all sit within four percentage points of the head-rotation baseline. Pooled across conditions, each of the five general audio baselines scored within one percentage point of the overall random baseline of 41.04\%, although individual families still deviate: Qwen3-Omni-30B-A3B-Instruct scored 12.7 percentage points above the source-motion baseline on direct-path FOA.

\subsection{Open-ended results by task}
\paragraph{Open-ended scores across tasks.}
Higher closed-set accuracy did not consistently predict better explanations. Table~\ref{tab:free-response-results} reports open-ended scores for the three tasks as percentages of the 400 points available per task and condition. Credit for a conclusion or time interval is capped by the credit for the supporting spatial observations. On direct-path FOA, Qwen3.8-Omni-Flash with medium reasoning outscored the default configuration on translation explanations (60.25\% versus 49.25\%) but scored lower on head turns and multistage descriptions. On binaural multistage descriptions, Qwen3-Omni-30B-A3B-Instruct outperformed Qwen3.8-Omni-Flash with medium reasoning in both acoustic conditions. Table~\ref{tab:raw-explanations} gives the raw scores for the same tasks and recordings.

\begin{table}[!tp]
\centering
\caption{Open-ended scores (\% of 400 points per task and condition). D/R denote direct-path/reverberant audio.}
\label{tab:free-response-results}
\fontsize{9}{10.7}\selectfont
\setlength{\tabcolsep}{4pt}
\begin{tabular*}{\textwidth}{@{\extracolsep{\fill}}lrrrrrr@{}}
\toprule
 & \multicolumn{2}{c}{\shortstack{Head-turn\\explanation}} & \multicolumn{2}{c}{\shortstack{Translation\\explanation}} & \multicolumn{2}{c}{\shortstack{Multistage\\description}}\\
\cmidrule(lr){2-3}\cmidrule(lr){4-5}\cmidrule(lr){6-7}
Model & D & R & D & R & D & R\\
\midrule
\rowcolor{tablegroup}
\multicolumn{7}{c}{\rule{0pt}{2.3ex}\textbf{FOA input}}\\
Qwen3.8-Omni-Flash & \textbf{80.25} & \textbf{68.25} & 49.25 & 47.50 & \textbf{63.00} & \textbf{58.25}\\
Qwen3.8-Omni-Flash (low) & 76.75 & 49.75 & \textbf{61.50} & 73.25 & 43.00 & 46.00\\
Qwen3.8-Omni-Flash (medium) & 70.50 & 56.50 & 60.25 & \textbf{75.25} & 42.25 & 43.00\\
Gemini 3.8 Flash & 24.25 & 31.75 & 17.75 & 20.25 & 37.50 & 41.00\\
GPT-audio-1.5 & 15.25 & 10.50 & 0.25 & 1.50 & 19.50 & 18.75\\
\addlinespace[2pt]
Spatial-Omni SO-7B-MIX & 9.50 & 12.00 & 3.50 & 6.00 & 5.00 & 0.00\\
Spatial-Omni SO-30B & 29.00 & 21.75 & 24.75 & 10.88 & 0.00 & 0.00\\
Spatial-Omni SO-7B & 16.25 & 13.50 & 10.88 & 8.38 & 0.00 & 0.50\\
Spatial-Omni SO-AF3 & 6.25 & 5.50 & 5.75 & 7.50 & 25.75 & 16.50\\
Spatial-Omni SO-4B & 9.00 & 7.50 & 0.13 & 8.63 & 14.75 & 13.75\\
JAEGER (audio-only, Neural IV) & 0.00 & 0.00 & 3.25 & 3.38 & 22.25 & 20.00\\
ST-AudioLM & 0.00 & 0.00 & 0.38 & 0.00 & 0.00 & 0.00\\
\addlinespace[2pt]
Qwen2.5-Omni-7B & 0.00 & 0.00 & 1.50 & 2.13 & 10.00 & 8.50\\
Audio Flamingo 3 & 0.00 & 1.00 & 2.13 & 2.88 & 40.75 & 38.50\\
Phi-4-multimodal-instruct & 4.00 & 0.25 & 3.63 & 3.75 & 40.75 & 37.25\\
MiDashengLM-7B-1021-BF16 & 0.00 & 0.00 & 1.38 & 1.13 & 20.75 & 20.75\\
Qwen3-Omni-30B-A3B-Instruct & 15.25 & 10.25 & 29.00 & 25.75 & 58.00 & 52.25\\
\midrule
\rowcolor{tablegroup}
\multicolumn{7}{c}{\rule{0pt}{2.3ex}\textbf{Binaural input}}\\
Qwen3.8-Omni-Flash & 40.25 & 36.25 & 48.50 & 51.50 & 50.00 & 43.50\\
Qwen3.8-Omni-Flash (low) & 58.50 & 48.75 & \textbf{66.75} & \textbf{74.75} & 39.50 & 31.75\\
Qwen3.8-Omni-Flash (medium) & \textbf{65.25} & \textbf{62.25} & 65.00 & 71.50 & 34.00 & 33.25\\
Gemini 3.8 Flash & 23.25 & 31.75 & 19.25 & 15.50 & 39.00 & 48.00\\
GPT-audio-1.5 & 9.00 & 10.25 & 1.50 & 1.25 & 16.50 & 19.75\\
\addlinespace[2pt]
AURA & 1.00 & 0.25 & 3.13 & 1.75 & 19.00 & 16.00\\
MiDashengLM-Spatial & 7.25 & 12.25 & 12.00 & 14.63 & 10.50 & 15.75\\
BAT & 0.00 & 0.00 & 0.00 & 0.00 & 0.00 & 0.00\\
OWL & 0.00 & 0.00 & 0.00 & 0.00 & 0.00 & 0.00\\
\addlinespace[2pt]
Qwen2.5-Omni-7B & 0.00 & 0.00 & 2.38 & 2.63 & 4.00 & 7.25\\
Audio Flamingo 3 & 0.00 & 0.25 & 3.25 & 3.75 & 38.50 & 38.75\\
Phi-4-multimodal-instruct & 3.00 & 0.00 & 3.63 & 3.63 & 35.75 & 38.50\\
MiDashengLM-7B-1021-BF16 & 0.00 & 0.00 & 1.00 & 1.00 & 20.00 & 23.50\\
Qwen3-Omni-30B-A3B-Instruct & 11.00 & 10.25 & 28.25 & 23.25 & \textbf{51.50} & \textbf{60.00}\\
\bottomrule
\end{tabular*}
\end{table}

\paragraph{No credit for unsupported conclusions.}
Despite their identical overall accuracy on direct-path FOA, Gemini~3.8 Flash earned an open-ended score of 26.50\% and Spatial-Omni SO-7B-MIX earned 6.00\%. The rubric checks whether a model's stated observations support its conclusion. In the head-turn example in Appendix~\ref{app:response-example}, Gemini~3.8 Flash correctly inferred that the source also moved but misidentified both sound directions, earning four of eight raw points and no effective points. Timing judgments likewise depended on correct spatial descriptions. Spatial-Omni SO-30B earned 120 of 400 raw points on direct-path FOA for assigning descriptions to stages, but its effective score was zero because the descriptions misidentified the spatial changes.

\subsection{Reasoning configuration and observation controls}
\label{sec:reasoning}

\begin{figure}[!htp]
\centering
\setlength{\abovecaptionskip}{3pt}
\includegraphics[width=\linewidth,trim=0 14bp 0 0,clip]{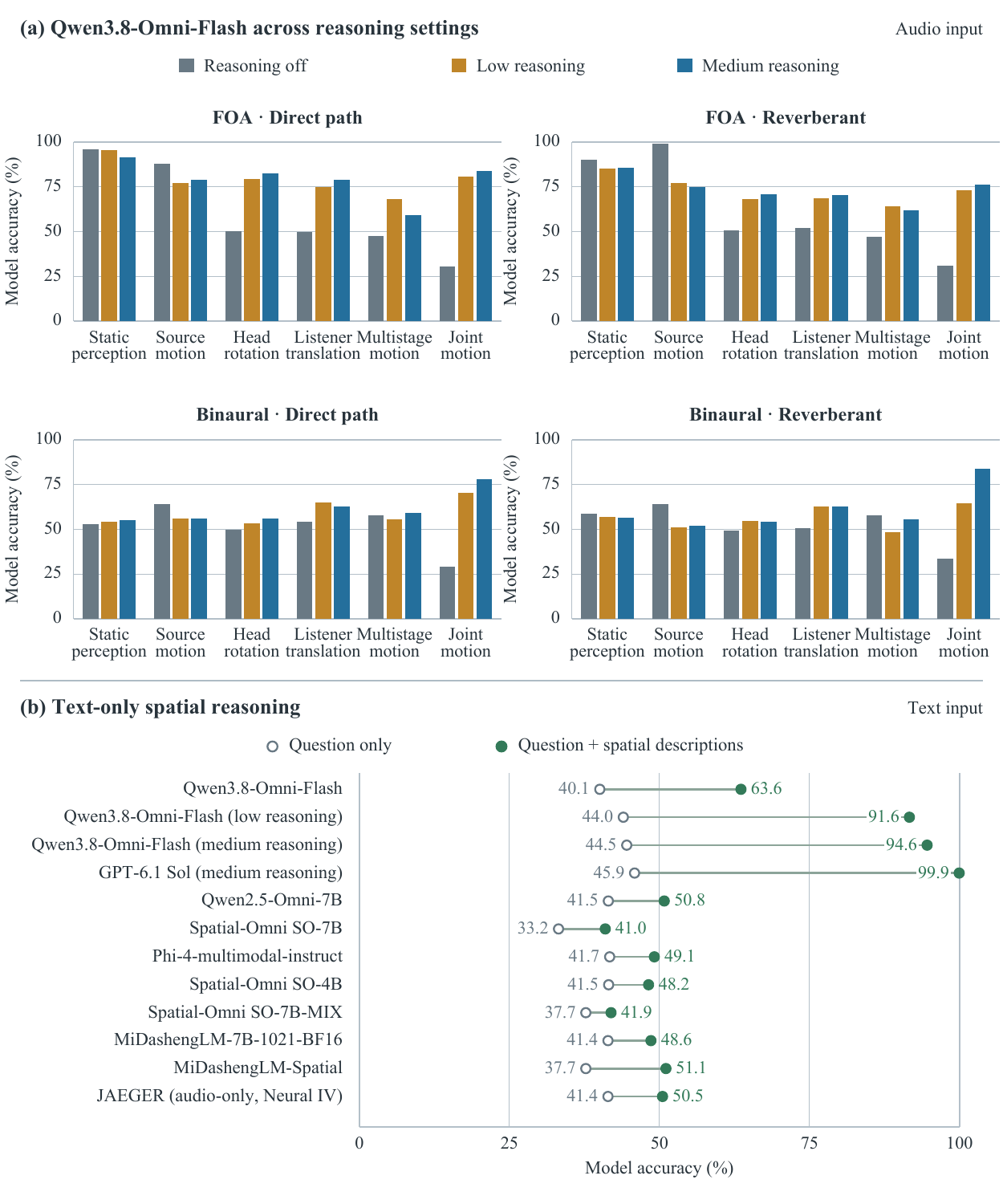}
\caption{Reasoning analyses in MovingListenerBench. Panel (a) compares Qwen3.8-Omni-Flash across reasoning settings; panel (b) compares text-only accuracy with and without correct spatial descriptions.}
\label{fig:reasoning-analysis}
\end{figure}

\paragraph{Reasoning settings and motion performance.}
Reasoning does not raise accuracy uniformly: it improves every family in which a heard change must be attributed to a movement and degrades the two families that a stationary listener can answer. Across four conditions, Qwen3.8-Omni-Flash scores 67.14\% with low reasoning and 69.13\% with medium, versus 52.96\% by default. On direct-path FOA, translation-direction accuracy is 77.65\% and 84.12\%, versus 1.76\% without reasoning; joint-motion accuracy is 80.67\% and 84.00\%, versus 30.33\%. Panel (a) of Figure~\ref{fig:reasoning-analysis} shows that reasoning helps and hurts different families. We compared the default and medium runs question by question with exact McNemar tests. The four families in which a heard change must be attributed to a movement all improved (\(p\le0.002\)), most sharply on joint motion, from 372 to 967 correct of 1,200 paired answers. The two families that a stationary listener can answer moved the other way: fixed-listener source motion fell from 315 to 262 of 400 (\(p<0.001\)), and static perception declined on FOA and was unchanged on binaural audio. The gains also depend on the input format. Listener translation and joint motion improved in all four conditions, whereas head rotation and multistage motion improved only on FOA and did not change significantly on binaural audio. Reasoning did not compensate for the weaker head-rotation evidence this model recovers from binaural recordings. The open-ended score rises only from 53.04\% by default to 55.85\% with low and 56.58\% with medium reasoning, and the direction varies by task: translation-compensation explanations improve while multistage descriptions decline, so higher closed-set accuracy does not imply uniformly better explanations (Appendix~\ref{app:reasoning}).

\paragraph{Reasoning with spatial observations supplied as text.}
A failure on real audio has two possible sources: the model may not recover the spatial cue from the recording, or it may recover the cue and still misread what the change implies. Removing the audio and supplying the observations directly isolates the second stage. We evaluate 1,760 closed-set questions without audio in two conditions: question-only prompts contain the question and options, and the second condition adds task-verified spatial descriptions derived from scene geometry. The six families contain 60 static-perception, 100 source-motion, 550 head-rotation, 550 translation, 200 multistage, and 300 joint-motion questions. Overall accuracy pools all questions rather than averaging the family percentages. Panel (b) of Figure~\ref{fig:reasoning-analysis} shows the overall change after supplying descriptions, while Table~\ref{tab:text-diagnostic} compares both text-input conditions across the six families. GPT-6.1 Sol achieves 99.94\% with descriptions, and Qwen3.8-Omni-Flash scores 91.65\% with low reasoning and 94.60\% with medium, against 63.58\% by default, so the encoded questions are solvable once the observations are given. The eight models evaluated without a reasoning mode gain between 4.20 and 13.35 percentage points, and the best of them reaches 51.08\%.

Supplying the observations helps only the models that reason. For the reasoning-enabled configurations the text version is close to solved, so what remains unsolved on audio is the recovery of the observations rather than the inference that follows: the same model answers 94.60\% here and 69.13\% on audio pooled over the four conditions, and head rotation accounts for nearly all of its remaining errors at both reasoning settings. The eight models evaluated without a reasoning mode, which include every specialized spatial audio system in this diagnostic, improve only where the question does not ask what movement produced the change. They nearly solve the 300 questions that ask only how two observations differ. On the 1,460 questions that ask which movement produced the difference, whose uniform baseline is 42.07\%, they answer between 460 and 643 correctly, against 1,313 to 1,459 for GPT-6.1 Sol and the two reasoning-enabled Qwen3.8-Omni-Flash runs, and 819 for the default configuration. Head rotation and joint motion stay at chance: MiDashengLM-Spatial and JAEGER answer almost every static-perception and source-motion question correctly, yet neither exceeds the 50.00\% head-rotation or 28.33\% joint-motion baseline, and MiDashengLM-7B-1021-BF16 and Qwen2.5-Omni-7B land on those two baselines exactly. The translation family shows the same split within one family: these models answer every two-endpoint distance question correctly but only 0 and 11 of the 170 four-option questions asking which way the listener stepped, against a 25\% baseline, so their family scores in Table~\ref{tab:text-diagnostic} come from the distance questions alone. The descriptions are idealized, so these scores show what each system does once the observations are already correct (Appendix~\ref{app:text-diagnostic}). On that basis the two groups fail for different reasons: the reasoning-enabled configurations do not recover the observations from the audio, while the specialized spatial audio models cannot turn correct observations into a judgment about movement.



\subsection{Spatial input and acoustic conditions}
\paragraph{Audio format and room reflections.}
Audio format mattered more than room reflections, but only the default, reasoning-disabled run hid the cost of reverberation. In that default configuration, Qwen3.8-Omni-Flash was more accurate with FOA than with binaural input by $+5.7$ [3.9, 7.6] percentage points, whereas reverberation changed its accuracy by $+0.5$ [$-0.7$, $+1.8$] percentage points, an interval that spans zero. Each default estimate was averaged over the other factor, with paired 95\% bootstrap intervals in brackets. With reasoning enabled the FOA advantage grew to $+16.82$ percentage points at low effort and $+15.45$ at medium, and reverberation then cost $7.90$ and $7.60$ percentage points on FOA while leaving binaural accuracy essentially unchanged ($-1.65$ and $+0.20$ percentage points). For Gemini and GPT, the corresponding format intervals included zero. The format difference on open-ended questions depended on the task. For direct-path head-turn explanations, Qwen earned 80.25\% of the available points with FOA and 40.25\% with binaural input. For direct-path translation explanations, the corresponding scores were 49.25\% and 48.50\%.

\begin{table}[!tp]
\centering
\caption{Closed-set accuracy (\%) by task family on text-only questions with and without correct spatial descriptions.}
\label{tab:text-diagnostic}
\fontsize{9.4}{11.3}\selectfont
\setlength{\tabcolsep}{2pt}
\begin{tabular*}{\textwidth}{@{\extracolsep{\fill}}lrrrrrrr@{}}
\toprule
Model & \shortstack{Static\\perception} & \shortstack{Source\\motion} & \shortstack{Head\\rotation} & \shortstack{Listener\\translation} & \shortstack{Multistage\\motion} & \shortstack{Joint\\motion} & Overall\\
\midrule
\rowcolor{tablegroup}
\multicolumn{8}{c}{\rule{0pt}{2.3ex}\textbf{Question only}}\\
GPT-6.1 Sol (medium reasoning) & 31.67 & 33.00 & 50.55 & 42.18 & 47.50 & 50.00 & 45.85\\
Qwen3.8-Omni-Flash & 31.67 & 30.00 & 49.82 & 36.36 & 49.50 & 27.67 & 40.06\\
Qwen3.8-Omni-Flash (low reasoning) & 33.33 & 31.00 & 51.45 & 41.64 & 47.50 & 38.67 & 43.98\\
Qwen3.8-Omni-Flash (medium reasoning) & 31.67 & 32.00 & 51.09 & 40.18 & 48.50 & 44.67 & 44.55\\
\midrule
Qwen2.5-Omni-7B & 35.00 & 32.00 & 50.00 & 42.00 & 46.00 & 26.33 & 41.48\\
Spatial-Omni SO-7B & 35.00 & 34.00 & 34.91 & 33.09 & 44.50 & 22.00 & 33.18\\
Phi-4-multimodal-instruct & 33.33 & 34.00 & 50.00 & 43.09 & 46.00 & 25.33 & 41.70\\
Spatial-Omni SO-4B & 33.33 & 31.00 & 50.00 & 42.18 & 46.00 & 27.00 & 41.53\\
Spatial-Omni SO-7B-MIX & 28.33 & 37.00 & 50.18 & 34.55 & 35.00 & 24.67 & 37.73\\
MiDashengLM-7B-1021-BF16 & 35.00 & 33.00 & 50.00 & 42.18 & 46.50 & 25.00 & 41.42\\
MiDashengLM-Spatial & 31.67 & 31.00 & 50.36 & 30.18 & 46.50 & 26.00 & 37.73\\
JAEGER (audio-only, Neural IV) & 35.00 & 32.00 & 50.00 & 42.00 & 46.00 & 26.00 & 41.42\\
\midrule
\rowcolor{tablegroup}
\multicolumn{8}{c}{\rule{0pt}{2.3ex}\textbf{Question + spatial descriptions}}\\
GPT-6.1 Sol (medium reasoning) & 100.00 & 100.00 & 100.00 & 100.00 & 99.50 & 100.00 & 99.94\\
Qwen3.8-Omni-Flash & 100.00 & 100.00 & 63.45 & 65.82 & 58.50 & 43.67 & 63.58\\
Qwen3.8-Omni-Flash (low reasoning) & 100.00 & 100.00 & 77.09 & 98.55 & 99.50 & 96.00 & 91.65\\
Qwen3.8-Omni-Flash (medium reasoning) & 100.00 & 100.00 & 83.45 & 100.00 & 100.00 & 98.67 & 94.60\\
\midrule
Qwen2.5-Omni-7B & 95.00 & 100.00 & 49.82 & 51.27 & 48.00 & 28.33 & 50.80\\
Spatial-Omni SO-7B & 63.33 & 84.00 & 35.27 & 48.18 & 48.00 & 14.67 & 40.97\\
Phi-4-multimodal-instruct & 66.67 & 100.00 & 47.09 & 50.91 & 53.00 & 26.67 & 49.15\\
Spatial-Omni SO-4B & 66.67 & 95.00 & 46.73 & 47.09 & 57.50 & 27.33 & 48.18\\
Spatial-Omni SO-7B-MIX & 46.67 & 88.00 & 36.91 & 45.45 & 45.50 & 26.00 & 41.93\\
MiDashengLM-7B-1021-BF16 & 90.00 & 96.00 & 50.00 & 48.55 & 42.50 & 26.00 & 48.58\\
MiDashengLM-Spatial & 95.00 & 100.00 & 50.55 & 54.36 & 39.50 & 28.67 & 51.08\\
JAEGER (audio-only, Neural IV) & 95.00 & 100.00 & 49.82 & 52.36 & 48.00 & 24.67 & 50.51\\
\bottomrule
\end{tabular*}
\end{table}

\begin{table}[!tp]
\centering
\caption{Monaural and spatial-input controls pooled over both acoustic conditions (4,000 selection answers or 2,400 open-ended points). A--C denote the comparison model on mono, the spatial model on mono, and full spatial input. Spatial gain is C minus B in percentage points, with a paired 95\% bootstrap interval in brackets.}
\label{tab:matched-controls}
\small
\setlength{\tabcolsep}{4pt}
\begin{tabular}{@{}llrrrrrrr@{}}
\toprule
 & & \multicolumn{4}{c}{Closed-set accuracy (\%)} & \multicolumn{3}{c}{Open-ended score (\%)} \\
\cmidrule(lr){3-6}\cmidrule(lr){7-9}
Spatial model & Mono comparison & A & B & C & Spatial gain & A & B & C \\
\midrule
SO-7B-MIX & Qwen2.5-Omni-7B & 41.88 & 40.85 & 46.83 & $+5.98$ [4.38, 7.58] & 7.50 & 4.71 & 6.00 \\
SO-AF3 & Audio Flamingo 3 & 41.83 & 37.10 & 43.50 & $+6.40$ [3.97, 8.83] & 12.17 & 3.52 & 11.21 \\
SO-4B & Phi-4 multimodal & 41.18 & 23.63 & 41.40 & $+17.78$ [15.17, 20.43] & 15.21 & 3.75 & 8.96 \\
MiDasheng-Spatial & MiDashengLM-7B & 41.28 & 39.05 & 41.68 & $+2.63$ [1.15, 4.08] & 7.83 & 8.02 & 12.06 \\
SO-30B & Qwen3-Omni-30B-A3B & 42.03 & 39.43 & 45.85 & $+6.43$ [4.80, 8.13] & 31.29 & 4.94 & 14.40 \\
\bottomrule
\end{tabular}
\end{table}

\begin{figure}[!tp]
\centering
\setlength{\abovecaptionskip}{3pt}
\includegraphics[width=\linewidth,trim=0 6bp 0 0,clip]{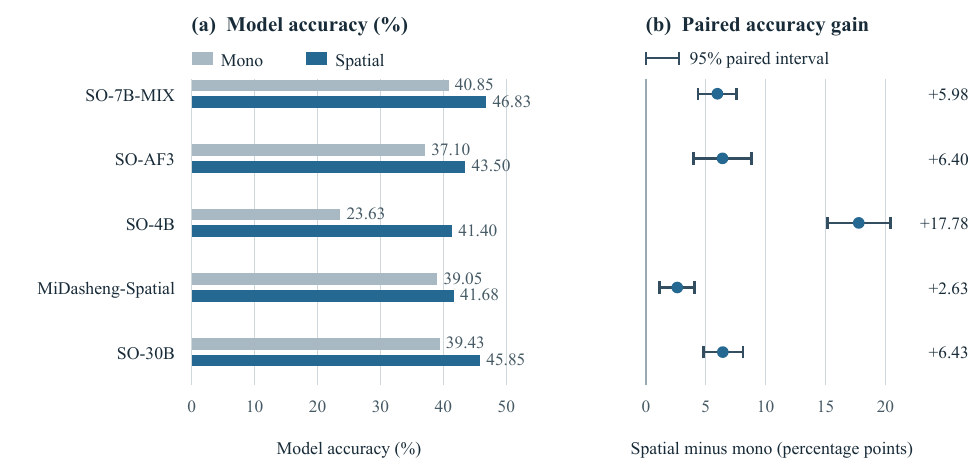}
\caption{Effect of spatial input on closed-set accuracy. Panel (a) compares monaural and full spatial inputs. Panel (b) shows the spatial gains with paired 95\% bootstrap intervals, retaining each question's two acoustic versions together.}
\label{fig:spatial-input-gains}
\end{figure}

The monaural controls keep the question, source and acoustic condition fixed. SO-7B-MIX, SO-AF3, SO-4B and SO-30B receive the omnidirectional FOA component $W$. MiDashengLM-Spatial receives the arithmetic mean of the two ear signals. These inputs preserve sound content, level changes and reverberation. Table~\ref{tab:matched-controls} compares a monaural model (A), the spatial model on the same mono signal (B), and the same spatial model on full FOA or binaural input (C). Comparing B with C varies the input to a single checkpoint. Comparing A with B also changes the input wrapper and training history. The SO-30B comparison uses Qwen3-Omni-30B-A3B-Instruct. Its open-ended score is 31.29\% for the comparison model on mono, 4.94\% for SO-30B on mono, and 14.40\% with full FOA. Selection gains from restoring spatial input therefore need not imply gains over the corresponding general model on open-ended explanations.
\begin{samepage}
\paragraph{Spatial channels improve closed-set accuracy consistently.}
Restoring spatial channels raised closed-set accuracy by 2.63--17.78 percentage points across five checkpoints, but it also changed whether a model returned a usable answer at all. SO-4B gained the most, from 23.63\% to 41.40\% (Figure~\ref{fig:spatial-input-gains}). Gains in open-ended scores varied across checkpoints. Appendix~\ref{app:inference} details these response-format effects. This makes it important to distinguish errors in interpreting spatial cues from failures to supply an answer in the requested format. BAT illustrates the distinction. With its supported localization prompts, BAT scored 68.33\% on static perception in direct-path binaural audio and 61.00\% in reverberant binaural audio. Accuracy was lower on motion tasks, where the model received the full benchmark questions and often failed to return a valid option, as shown in Appendix~\ref{app:prompt-reference}. Appendix~\ref{app:native-interfaces} reports the results of multistage adaptations and examines endpoint localization, segmentation, and channel inputs.
\par\end{samepage}

\subsection{Human evaluation}
\label{sec:human}
Eight human listeners answered 77.66\% of the binaural selection questions correctly, with a 95\% bootstrap interval over listeners and questions of [67.97, 86.41] and almost no difference between direct-path and reverberant audio (77.19\% versus 78.13\%). Table~\ref{tab:human-families} shows that performance varied across tasks in this subset. Listeners scored 91.96\% on source motion with a fixed listener, 85.42\% on listener translation, and 83.04\% on joint motion; multistage listener motion was lower at 63.54\%. The open-ended score was 88.5/128 (69.14\%) for direct-path audio and 74.5/128 (58.20\%) for reverberant audio, totaling 163/256 (63.67\%). These open-ended scores cover only two unique questions. Appendix~\ref{app:human-study} describes selection and playback, and Appendix~\ref{app:rubric} describes scoring. On the same 40 question IDs and both binaural conditions, Qwen3.8-Omni-Flash with medium reasoning scores 49/80 (61.25\%), compared with the human aggregate of 77.66\%. Table~\ref{tab:human-model-subset} reports selected models on this subset. This is a descriptive comparison: archived wording and replay or segmentation options differ, as detailed in Appendix~\ref{app:human-study}.

\begin{table}[tb]
\caption{Human accuracy by task family on binaural audio. Entries give correct responses/total and accuracy (\%).}
\label{tab:human-families}
\centering\small
\setlength{\tabcolsep}{5pt}
\begin{tabular*}{\textwidth}{@{\extracolsep{\fill}}lrrr@{}}
\toprule
Task family & Direct path & Reverberant & Combined\\
\midrule
Static perception & 40/56 (71.43\%) & 37/56 (66.07\%) & 77/112 (68.75\%)\\
Source motion, fixed listener & 50/56 (89.29\%) & 53/56 (94.64\%) & 103/112 (91.96\%)\\
Head rotation & 40/56 (71.43\%) & 41/56 (73.21\%) & 81/112 (72.32\%)\\
Listener translation & 42/48 (87.50\%) & 40/48 (83.33\%) & 82/96 (85.42\%)\\
Multistage listener motion & 29/48 (60.42\%) & 32/48 (66.67\%) & 61/96 (63.54\%)\\
Joint motion & 46/56 (82.14\%) & 47/56 (83.93\%) & 93/112 (83.04\%)\\
\midrule
All selection & 247/320 (77.19\%) & 250/320 (78.13\%) & 497/640 (77.66\%)\\
\bottomrule
\end{tabular*}
\end{table}

\section{Discussion}
\label{sec:discussion}
\paragraph{Spatial perception and motion reasoning as separable abilities.}
The MovingListenerBench results separate two abilities that spatial audio evaluation usually treats as one. A model can track a sound accurately and still fail to say what movement produced the change it tracked. The default Qwen3.8-Omni-Flash configuration scored 96.0\% on static perception and 88.0\% on source motion with a fixed listener, yet 50.2\% on head rotation, and within the translation family it judged distance with 91.43\% accuracy while identifying the direction of the listener's step with 1.76\%. The text-only diagnostic locates the failure. Given correct spatial descriptions and no audio, the specialized spatial audio models stayed at their head-rotation and joint-motion baselines, so a stronger spatial encoder would not by itself close the gap. Human listeners answered 72.32\% of the same head-rotation questions, so the items are answerable from the submitted audio. For the systems evaluated here, the limiting step is the inference from a heard change to the action behind it rather than the recovery of the cue.

\paragraph{Evidence from paired four-way rendering.}
Rendering every question in all four combinations of audio format and room reflections shows that the two factors interact. In the default, reasoning-disabled run the model is near chance on the motion families, so it is not reading the directional cue that reflections disturb, and its direct-path and reverberant scores differ little. With reasoning enabled, reverberation cost 7.75 percentage points on FOA across 4,000 answers while moving binaural accuracy by only 0.72 percentage points. Reverberation degraded direction judgments but left distance judgments intact: the direction-dependent subtypes dropped 8.69 percentage points over 3,580 items, while the distance-dependent subtypes were unchanged. The four conditions also rescaled differences rather than reordering models: the same configurations led in every condition, but direct-path FOA separated them far more widely than reverberant binaural did. One scope limit applies: the FOA-only and binaural-only specialized models are disjoint sets of checkpoints, so the difference between them cannot be read as a format effect.

\paragraph{Limitations and planned extensions.}
The benchmark uses simulated scenes whose queried cues pass acoustic checks, so transfer to real recordings, unfamiliar rooms, and individual hearing characteristics remains untested. Where feasible, we plan to add real recordings of source and listener motion, with documented trajectories and spatial annotations. Every item also contains a single target source. We plan to evaluate simultaneous sources, beginning with a target and a distractor, to examine whether models can follow the intended source and attribute heard changes to source or listener motion under overlapping sounds. That extension would retain paired audio formats and acoustic conditions, with all four versions rendered through the simulator; recording quality and label reliability would be checked before admission, and the spatial-cue checks would be adapted to distinguish evidence about the target from interference by other sources.

\section{Conclusion}
We introduced MovingListenerBench to evaluate spatial audio perception and reasoning when the source, the listener, or both move. Its six task families and 22 subtypes are evaluated with paired binaural and FOA recordings, with and without room reflections. Evaluating 19 models shows that strong localization does not ensure accurate reasoning about listener motion: several models score well above chance on static perception, yet on head rotation no configuration other than Qwen3.8-Omni-Flash with reasoning exceeds its random baseline in either acoustic condition. Qwen3.8-Omni-Flash with medium reasoning improves on every family that requires attributing a heard change to a movement, yet it is less accurate on the two families a stationary listener can answer, and its open-ended score changes little. Reasoning therefore does not raise performance across the board. Moreover, a text-only diagnostic locates the limit for each group: with correct spatial descriptions supplied and no audio, the reasoning-enabled configurations answer nearly all questions correctly, whereas the specialized spatial audio models stay at their head-rotation and joint-motion baselines. Accurate spatial hearing and reliable motion reasoning are both required, and strengthening either alone leaves the other as the bottleneck. In addition, matched monaural controls confirm that the spatial channels carry usable information, raising closed-set accuracy by 2.63 to 17.78 percentage points across five checkpoints. Finally, human listeners answered 77.66\% of a binaural subset correctly against 61.25\% for the strongest model configuration, so the remaining gap reflects the models rather than the questions.

\bibliographystyle{plainnat}
\begingroup
\small
\setlength{\bibsep}{0.5pt plus 0.3pt minus 0.3pt}
\bibliography{A}

@inproceedings{mmau,
  author = {Sakshi, S. and Tyagi, Utkarsh and Kumar, Sonal and Seth, Ashish and Selvakumar, Ramaneswaran and Nieto, Oriol and Duraiswami, Ramani and Ghosh, Sreyan and Manocha, Dinesh},
  title = {{MMAU}: A Massive Multi-Task Audio Understanding and Reasoning Benchmark},
  booktitle = {International Conference on Learning Representations},
  year = {2025},
  url = {https://proceedings.iclr.cc/paper_files/paper/2025/hash/d36f208919582785db965fe648b9fe59-Abstract-Conference.html}
}

@inproceedings{mmau-pro,
  author = {Kumar, Sonal and Sedl{\'a}{\v c}ek, {\v S}imon and Lokegaonkar, Vaibhavi and L{\'o}pez, Fernando and Yu, Wenyi and Anand, Nishit and Ryu, Hyeonggon and Chen, Lichang and Pli{\v c}ka, Maxim and Hlav{\'a}{\v c}ek, Miroslav and Ellingwood, William Fineas and Udupa, Sathvik and Hou, Siyuan and Ferner, Allison and Barahona, Sara and Bola{\~n}os, Cecilia and Rahi, Satish and Herrera-Alarc{\'o}n, Laura and Dixit, Satvik and Patil, Siddhi and Deshmukh, Soham and Koroshinadze, Lasha and Liu, Yao and Garcia Perera, Leibny Paola and Zanou, Eleni and Stafylakis, Themos and Chung, Joon Son and Harwath, David and Zhang, Chao and Manocha, Dinesh and Lozano-Diez, Alicia and Kesiraju, Santosh and Ghosh, Sreyan and Duraiswami, Ramani},
  title = {{MMAU-Pro}: A Challenging and Comprehensive Benchmark for Holistic Evaluation of Audio General Intelligence},
  booktitle = {Proceedings of the AAAI Conference on Artificial Intelligence},
  volume = {40}, pages = {22688--22697}, year = {2026},
  url = {https://ojs.aaai.org/index.php/AAAI/article/view/39430}
}

@inproceedings{bat,
  author = {Zheng, Zhisheng and Peng, Puyuan and Ma, Ziyang and Chen, Xie and Choi, Eunsol and Harwath, David},
  title = {{BAT}: Learning to Reason about Spatial Sounds with Large Language Models},
  booktitle = {Proceedings of the 41st International Conference on Machine Learning},
  pages = {61454--61469}, volume = {235}, publisher = {PMLR}, year = {2024},
  url = {https://proceedings.mlr.press/v235/zheng24i.html}
}

@article{SAIL,
  author = {Luo, Zhengding and Wu, Jinyang and Ma, Haozhe and Zhou, Yanghao and Gan, Woon-Seng and Wang, Wenwu},
  title = {{SAIL}: Spatial Audio Intelligence with Large Language Models via Disentangled Acoustic-Spatial Encoding and Dual-Stream {Q-Former}},
  journal = {arXiv preprint arXiv:2609.34347}, year = {2026},
  url = {https://arxiv.org/abs/2609.34347}
}

@inproceedings{starbench,
  author = {Liu, Zihan and Niu, Zhikang and Xiao, Qiuyang and Zheng, Zhisheng and Yuan, Ruoqi and Zang, Yuhang and Cao, Yuhang and Dong, Xiaoyi and Liang, Jianze and Chen, Xie and Sun, Leilei and Lin, Dahua and Wang, Jiaqi},
  title = {{STAR-Bench}: Probing Deep Spatio-Temporal Reasoning as Audio {4D} Intelligence},
  booktitle = {International Conference on Learning Representations}, year = {2026},
  url = {https://proceedings.iclr.cc/paper_files/paper/2026/hash/d9f8b5abc8e0926539ecbb492af7b2f1-Abstract-Conference.html}
}

@article{audiomotionbench,
  author = {Sun, Zhe and Cai, Yujun and Yao, Jiayu and Wang, Yiwei},
  title = {{AudioMotionBench}: Evaluating Auditory Motion Perception in Audio {LLMs}},
  journal = {arXiv preprint arXiv:2511.13273}, year = {2025},
  url = {https://arxiv.org/abs/2511.13273}
}

@inproceedings{Spatio-Temporal,
  author = {Hyun-Bin, Oh and Shimada, Kazuki and Takida, Yuhta and Sung-Bin, Kim and Uesaka, Toshimitsu and Shibuya, Takashi and Lee, Kyeongyoon and Oh, Tae-Hyun and Mitsufuji, Yuki},
  title = {Spatio-Temporal Audio Language Modeling for Dynamic Sound Sources},
  booktitle = {Proceedings of the 2026 Conference on Empirical Methods in Natural Language Processing},
  pages = {46568--46590}, year = {2026}, doi = {10.18653/2026.emnlp-main.2043},
  url = {https://aclanthology.org/2026.emnlp-main.2043/}
}

@article{spheraaudio,
  author = {You, Yuhuan and Guo, Wenxiang and Guo, Zhifang and Wang, Yuxuan and Xu, Jin},
  title = {Any Channel Count, One Token Stream: Incorporating Spatial Audio Understanding and Reasoning into Large Audio-Language Models},
  journal = {arXiv preprint arXiv:2611.18112}, year = {2026},
  url = {https://arxiv.org/abs/2611.18112}
}

@article{sonicworld,
  author = {Wei, Chenlong and Wang, Hanling and Lou, Mingjin and Shi, Yufan and Sun, Yandong and Yu, Sheldon and Zhu, Xiaohui and Jin, Xiaobo and Wang, Yiwei},
  title = {{SonicWorld}: Source-Centric Latent Dynamics for Spatial Audio Reasoning},
  journal = {arXiv preprint arXiv:2610.17131}, year = {2026},
  url = {https://arxiv.org/abs/2610.17131}
}

@article{wightman1999resolution,
  author = {Wightman, Frederic L. and Kistler, Doris J.},
  title = {Resolution of Front--Back Ambiguity in Spatial Hearing by Listener and Source Movement},
  journal = {The Journal of the Acoustical Society of America}, volume = {105}, number = {5},
  pages = {2841--2853}, year = {1999}, doi = {10.1121/1.426899},
  url = {https://doi.org/10.1121/1.426899}
}

@article{mcanally2014headmovement,
  author = {McAnally, Ken I. and Martin, Russell L.},
  title = {Sound Localization with Head Movement: Implications for {3-D} Audio Displays},
  journal = {Frontiers in Neuroscience}, volume = {8}, pages = {210}, year = {2014},
  doi = {10.3389/fnins.2014.00210}, url = {https://doi.org/10.3389/fnins.2014.00210}
}

@article{krause2024moving,
  author = {Krause, Daniel Aleksander and Garc{\'i}a-Barrios, Guillermo and Politis, Archontis and Mesaros, Annamaria},
  title = {Binaural Sound Source Distance Estimation and Localization for a Moving Listener},
  journal = {IEEE/ACM Transactions on Audio, Speech, and Language Processing},
  volume = {32}, pages = {996--1011}, year = {2024}, doi = {10.1109/TASLP.2023.3346297},
  url = {https://doi.org/10.1109/TASLP.2023.3346297}
}

@inproceedings{minegomotion,
  author = {Min, Anna and Chen, Ziyang and Zhao, Hang and Owens, Andrew},
  title = {Supervising Sound Localization by In-the-wild Egomotion},
  booktitle = {Proceedings of the IEEE/CVF Conference on Computer Vision and Pattern Recognition},
  pages = {23936--23946}, year = {2025},
  url = {https://openaccess.thecvf.com/content/CVPR2025/html/Min_Supervising_Sound_Localization_by_In-the-wild_Egomotion_CVPR_2025_paper.html}
}

@article{masu,
  author = {Wijngaard, Gijs and Gamper, Hannes and Braun, Sebastian},
  title = {{SciPhi-Chat}: Training a Spatial Audio Agent for Question Answering, Dialogue, and Tool Use},
  journal = {arXiv preprint arXiv:2611.04114}, year = {2026},
  url = {https://arxiv.org/abs/2611.04114}
}

@article{omniecho,
  author = {Liu, Ruixun and Wang, Yuxuan and Xie, Jiacheng and You, Yuhuan and Cai, Donghua and Lin, Junming and Chen, Xiong-Hui and Guo, Zhifang and Chu, Yunfei and Yang, Qize and Cheng, Xize and Xu, Jin and Zhong, Yiwu},
  title = {{OmniEcho}: Audio-Visual Spatial Understanding for Omni-Modal Embodied Agents},
  journal = {arXiv preprint arXiv:2609.23407}, year = {2026},
  url = {https://arxiv.org/abs/2609.23407}
}

@article{AudioWorldSim,
  author = {Zerkowski, Luis Vitor and Velho, Luiz},
  title = {{AudioWorldSim}: Realistic Binaural Audio Datasets for World Models},
  journal = {arXiv preprint arXiv:2608.21075}, year = {2026},
  url = {https://arxiv.org/abs/2608.21075}
}

@inproceedings{Soundspaces,
  author = {Chen, Changan and Schissler, Carl and Garg, Sanchit and Kobernik, Philip and Clegg, Alexander and Calamia, Paul and Batra, Dhruv and Robinson, Philip and Grauman, Kristen},
  title = {{SoundSpaces 2.0}: A Simulation Platform for Visual-Acoustic Learning},
  booktitle = {Advances in Neural Information Processing Systems},
  volume = {35}, pages = {8896--8911}, year = {2022},
  url = {https://proceedings.neurips.cc/paper_files/paper/2022/hash/3a48b0eaba26ba862220a307a9edb0bb-Abstract-Datasets_and_Benchmarks.html}
}

@inproceedings{ears,
  author = {Richter, Julius and Wu, Yi-Chiao and Krenn, Steven and Welker, Simon and Lay, Bunlong and Watanabe, Shinji and Richard, Alexander and Gerkmann, Timo},
  title = {{EARS}: An Anechoic Fullband Speech Dataset Benchmarked for Speech Enhancement and Dereverberation},
  booktitle = {Interspeech}, pages = {4873--4877}, year = {2024}, doi = {10.21437/Interspeech.2024-153},
  url = {https://www.isca-archive.org/interspeech_2024/richter24_interspeech.html}
}

@inproceedings{rwcp,
  author = {Nakamura, Satoshi and Hiyane, Kazuo and Asano, Futoshi and Nishiura, Takanobu and Yamada, Takeshi},
  title = {Acoustical Sound Database in Real Environments for Sound Scene Understanding and Hands-Free Speech Recognition},
  booktitle = {Proceedings of the Second International Conference on Language Resources and Evaluation}, year = {2000},
  url = {https://aclanthology.org/L00-1264/}
}

@inproceedings{esc50,
  author = {Piczak, Karol J.}, title = {{ESC}: Dataset for Environmental Sound Classification},
  booktitle = {Proceedings of the 23rd ACM International Conference on Multimedia}, year = {2015},
  doi = {10.1145/2733373.2806390}, url = {https://doi.org/10.1145/2733373.2806390}
}

@article{gise51,
  author = {Yadav, Sarthak and Foster, Mary Ellen},
  title = {{GISE-51}: A Scalable Isolated Sound Events Dataset},
  journal = {arXiv preprint arXiv:2103.12306}, year = {2021},
  url = {https://arxiv.org/abs/2103.12306}
}

@article{spatialomni,
  author = {Zhu, Zhiyuan and Chen, Yixuan and Shao, Yiwen and Guo, Wenxiang and Pan, Changhao and Zhang, Yu and Wang, Yuxiang and Liu, Wei and Zhang, Houhua and Zeng, Chengkuan and Cheng, Wenbo and Liu, Yunxi and Yang, Rui and Yves, Steve and Bo, Liefeng and Zhao, Zhou},
  title = {{Spatial-Omni}: Spatial Audio Understanding Integration in Multimodal {LLMs} via {FOA} Encoding},
  journal = {arXiv preprint arXiv:2606.10738}, year = {2026},
  url = {https://arxiv.org/abs/2606.10738}
}

@inproceedings{jaeger,
  author = {Liu, Zhan and Tang, Changli and Wang, Yuxin and Zhu, Zhiyuan and Chen, Youjun and Shao, Yiwen and Wang, Tianzi and Ke, Lei and Jin, Zengrui and Zhang, Chao},
  title = {{JAEGER}: Joint {3D} Audio-Visual Grounding and Reasoning in Simulated Physical Environments},
  booktitle = {Proceedings of the 43rd International Conference on Machine Learning},
  volume = {306}, pages = {78566--78578}, publisher = {PMLR}, year = {2026},
  url = {https://proceedings.mlr.press/v306/liu26ea.html}
}

@article{midasheng,
  author = {Hu, Jinbo and Su, Hang and Fan, Lichun and Dinkel, Heinrich and Li, Gang and Dai, Zhanchen and Zhang, Yiru and Liu, Chang and Wang, Peng and Wu, Junnan and Luan, Jian and Zou, Cong and Qu, Heng},
  title = {{MiDashengLM-Spatial}: Unifying General Audio Understanding and Spatial Awareness},
  journal = {arXiv preprint arXiv:2610.11156}, year = {2026},
  url = {https://arxiv.org/abs/2610.11156}
}

@article{aura,
  author = {Han, Boyan and Wang, Xiaoyan and Sun, Zhe and Wang, Ziqi and Cai, Yujun and Cao, Hongli and Wang, Yiwei and Yang, Ming-Hsuan and An, Liang},
  title = {{AURA}: Auditory Spatial Intelligence via a Unified Representation from a General-Audio Encoder through Complete Alignment},
  journal = {arXiv preprint arXiv:2611.13687}, year = {2026},
  url = {https://arxiv.org/abs/2611.13687}
}

@inproceedings{Owl,
  author = {Biswas, Subrata and Khan, Mohammad and Islam, Bashima},
  title = {{OWL}: Geometry-Aware Spatial Reasoning for Audio Large Language Models},
  booktitle = {International Conference on Learning Representations}, year = {2026},
  url = {https://proceedings.iclr.cc/paper_files/paper/2026/hash/22f5d8e689d2a011cd8ead552ed59052-Abstract-Conference.html}
}

@article{qwen38,
  author = {{Qwen Team}},
  title = {{Qwen3.8-Omni}: Towards Native Omni-Modal Agents},
  journal = {arXiv preprint arXiv:2609.25611}, year = {2026},
  url = {https://arxiv.org/abs/2609.25611}
}

@techreport{gemini38,
  author = {{Google DeepMind}},
  title = {{Gemini 3.8 Flash} Model Card},
  institution = {Google DeepMind}, year = {2026},
  url = {https://deepmind.google/models/model-cards/gemini-3-8-flash/}
}

@techreport{gpt61sol,
  author = {{OpenAI}},
  title = {{OpenAI Addendum: GPT-6.1 Sol System Card}},
  institution = {OpenAI}, year = {2026},
  url = {https://cdn.openai.com/pdf/38e3efcf-545e-44cd-99ec-2b7eb395f4cc/oai_GPT_6_1_Sol.pdf}
}

@inproceedings{listen-Think,
  title={Listen, think, and understand},
  author={Gong, Yuan and Luo, Hongyin and Liu, Alexander and Karlinsky, Leonid and Glass, James R},
  booktitle={International Conference on Learning Representations},
  year={2024},
  url = {https://proceedings.iclr.cc/paper_files/paper/2024/hash/510d0935b543a29d686f93fa52d1c288-Abstract-Conference.html}
}

@inproceedings{salmonn,
  title={{SALMONN}: Towards generic hearing abilities for large language models},
  author={Tang, Changli and Yu, Wenyi and Sun, Guangzhi and Chen, Xianzhao and Tan, Tian and Li, Wei and Lu, Lu and Ma, Zejun and Zhang, Chao},
  booktitle={International Conference on Learning Representations},
  year={2024},
  url = {https://proceedings.iclr.cc/paper_files/paper/2024/hash/476ab8f369e489c04187ba84f68cfa68-Abstract-Conference.html}
}

@inproceedings{AudioFlamingo,
  title={{Audio Flamingo}: a novel audio language model with few-shot learning and dialogue abilities},
  author={Kong, Zhifeng and Goel, Arushi and Badlani, Rohan and Ping, Wei and Valle, Rafael and Catanzaro, Bryan},
  booktitle={Proceedings of the 41st International Conference on Machine Learning},
  pages={25125--25148},
  year={2024},
  url = {https://proceedings.mlr.press/v235/kong24a.html}
}

@inproceedings{AudioFlamingo2,
  title={{Audio Flamingo 2}: An Audio-Language Model with Long-Audio Understanding and Expert Reasoning Abilities},
  author={Ghosh, Sreyan and Kong, Zhifeng and Kumar, Sonal and Sakshi, S and Kim, Jaehyeon and Ping, Wei and Valle, Rafael and Manocha, Dinesh and Catanzaro, Bryan},
  booktitle={International Conference on Machine Learning},
  pages={19358--19405},
  year={2025},
  organization={PMLR},
  url = {https://proceedings.mlr.press/v267/ghosh25b.html}
}

@inproceedings{AudioThinker,
  title={{Audio-Thinker}: Guiding Large Audio Language Model When and How to Think via Reinforcement Learning},
  author={Wu, Shu and Li, Chenxing and Wang, Wenfu and Zhang, Hao and Wang, Hualei and Yu, Meng and Yu, Dong},
  booktitle={Proceedings of the AAAI Conference on Artificial Intelligence},
  volume={40},
  pages={33962--33970},
  year={2026}
}

@article{Qwen2-Audio,
  title={{Qwen2-Audio} Technical Report},
  author={Chu, Yunfei and Xu, Jin and Yang, Qian and Wei, Haojie and Wei, Xipin and Guo,  Zhifang and Leng, Yichong and Lv, Yuanjun and He, Jinzheng and Lin, Junyang and Zhou, Chang and Zhou, Jingren},
  journal={arXiv preprint arXiv:2407.10759},
  year={2024},
  url = {https://arxiv.org/abs/2407.10759}
}

@misc{Kimi-Audio,
      title={{Kimi-Audio} Technical Report}, 
      author={{KimiTeam}},
      year={2025},
      eprint={2504.18425},
      archivePrefix={arXiv},
  url = {https://arxiv.org/abs/2504.18425}
}

@inproceedings{Gama,
  title={{GAMA}: A Large Audio-Language Model with Advanced Audio Understanding and Complex Reasoning Abilities},
  author={Ghosh, Sreyan and Kumar, Sonal and Seth, Ashish and Evuru, Chandra Kiran Reddy and Tyagi, Utkarsh and Sakshi, S and Nieto, Oriol and Duraiswami, Ramani and Manocha, Dinesh},
  booktitle={Proceedings of the 2024 Conference on Empirical Methods in Natural Language Processing},
  pages={6288--6313},
  year={2024},
  url = {https://aclanthology.org/2024.emnlp-main.361/}
}

@article{Gemini2.5,
  title={{Gemini 2.5}: Pushing the frontier with advanced reasoning, multimodality, long context, and next generation agentic capabilities},
  author={Comanici, Gheorghe and Bieber, Eric and Schaekermann, Mike and Pasupat, Ice and Sachdeva, Noveen and Dhillon, Inderjit and Blistein, Marcel and Ram, Ori and Zhang, Dan and Rosen, Evan and others},
  journal={arXiv preprint arXiv:2507.06261},
  year={2025},
  url = {https://arxiv.org/abs/2507.06261}
}

@article{SLAM-LLM,
  title={{SLAM-LLM}: A Modular, Open-Source Multimodal Large Language Model Framework and Best Practice for Speech, Language, Audio and Music Processing},
  author={Ma, Ziyang and Yang, Guanrou and Chen, Wenxi and Gao, Zhifu and Du, Yexing and Li, Xiquan and Zheng, Zhisheng and Zhu, Haina and Zhuo, Jianheng and Song, Zheshu and others},
  journal={IEEE Journal of Selected Topics in Signal Processing},
  year={2026},
  publisher={IEEE},
  url = {https://ieeexplore.ieee.org/abstract/document/11346946}
}

@article{spur,
  title={{SPUR}: A Plug-and-Play Framework for Integrating Spatial Audio Understanding and Reasoning into Large Audio-Language Models},
  author={Sakshi, S and Lokegaonkar, Vaibhavi and Zhang, Neil and Duraiswami, Ramani and Ghosh, Sreyan and Manocha, Dinesh and Lu, Lie},
  journal={arXiv preprint arXiv:2511.06606},
  year={2025}
}

@article{wearvox,
  title={{WearVox}: An Egocentric Multichannel Voice Assistant Benchmark for Wearables},
  author={Lin, Zhaojiang and Xu, Yong and Sun, Kai and Zheng, Jing and Huang, Yin and Appini, Surya Teja and Narang, Krish and Tao, Renjie and Jain, Ishan Kapil and Arora, Siddhant and others},
  journal={arXiv preprint arXiv:2601.02391},
  year={2026}
}

@inproceedings{Dspast,
  title={{DSpAST}: Disentangled Representations for Spatial Audio Reasoning with Large Language Models},
  author={Wilkinghoff, Kevin and Tan, Zheng-Hua},
  booktitle={ICASSP 2026-2026 IEEE International Conference on Acoustics, Speech and Signal Processing (ICASSP)},
  pages={14747--14751},
  year={2026},
  organization={IEEE},
  url = {https://ieeexplore.ieee.org/abstract/document/11460926}
}

@inproceedings{Hearyouare,
  title={Hear You Are: Teaching {LLMs} Spatial Reasoning with Vision and Spatial Sound},
  author={Ryu, Hyeonggon and Chung, Joon Son and Harwath, David},
  booktitle={Proceedings of the IEEE/CVF conference on computer vision and pattern recognition},
  pages={38606--38615},
  year={2026}
}

@inproceedings{Matterport3d,
  title={{Matterport3D}: Learning from {RGB-D} Data in Indoor Environments},
  author={Chang, Angel and Dai, Angela and Funkhouser, Thomas and Halber, Maciej and Niessner, Matthias and Savva, Manolis and Song, Shuran and Zeng, Andy and Zhang, Yinda},
  booktitle={International Conference on 3D Vision (3DV)},
  year={2017}
}

@inproceedings{freesound,
  author={Font, Frederic and Roma, Gerard and Serra, Xavier},
  title={{Freesound} Technical Demo},
  booktitle={Proceedings of the 21st ACM International Conference on Multimedia},
  pages={411--412},
  year={2013},
  doi={10.1145/2502081.2502245}
}

@inproceedings{trea,
  author = {Bhattacharya, Debarpan and Kulkarni, Apoorva and Ganapathy, Sriram},
  title = {Benchmarking and Confidence Evaluation of {LALMs} For Temporal Reasoning},
  booktitle = {Interspeech 2025},
  pages = {2068--2072},
  year = {2025},
  doi = {10.21437/Interspeech.2025-1228},
  url = {https://www.isca-archive.org/interspeech_2025/bhattacharya25b_interspeech.html}
}

@article{allen1979image,
  author = {Allen, Jont B. and Berkley, David A.},
  title = {Image Method for Efficiently Simulating Small-Room Acoustics},
  journal = {The Journal of the Acoustical Society of America},
  volume = {65},
  number = {4},
  pages = {943--950},
  year = {1979},
  doi = {10.1121/1.382599},
  url = {https://doi.org/10.1121/1.382599}
}

@article{hartmann1983rooms,
  author = {Hartmann, William M.},
  title = {Localization of Sound in Rooms},
  journal = {The Journal of the Acoustical Society of America},
  volume = {74},
  number = {5},
  pages = {1380--1391},
  year = {1983},
  doi = {10.1121/1.390163},
  url = {https://doi.org/10.1121/1.390163}
}

@article{qwen25omni,
  author = {Xu, Jin and Guo, Zhifang and He, Jinzheng and Hu, Hangrui and He, Ting and Bai, Shuai and Chen, Keqin and Wang, Jialin and Fan, Yang and Dang, Kai and Zhang, Bin and Wang, Xiong and Chu, Yunfei and Lin, Junyang},
  title = {{Qwen2.5-Omni} Technical Report},
  journal = {arXiv preprint arXiv:2503.20215}, year = {2025},
  url = {https://arxiv.org/abs/2503.20215}
}

@article{audioflamingo3,
  author = {Goel, Arushi and Ghosh, Sreyan and Kim, Jaehyeon and Kumar, Sonal and Kong, Zhifeng and Lee, Sang-gil and Yang, Chao-Han Huck and Duraiswami, Ramani and Manocha, Dinesh and Valle, Rafael and Catanzaro, Bryan},
  title = {{Audio Flamingo 3}: Advancing Audio Intelligence with Fully Open Large Audio Language Models},
  journal = {arXiv preprint arXiv:2507.08128}, year = {2025},
  url = {https://arxiv.org/abs/2507.08128}
}

@article{phi4multimodal,
  author = {Abouelenin, Abdelrahman and Ashfaq, Atabak and Atkinson, Adam and Awadalla, Hany and Bach, Nguyen and Bao, Jianmin and others},
  title = {{Phi-4-Mini} Technical Report: Compact yet Powerful Multimodal Language Models via Mixture-of-{LoRAs}},
  journal = {arXiv preprint arXiv:2503.01743}, year = {2025},
  url = {https://arxiv.org/abs/2503.01743}
}

@article{midashengbase,
  author = {Dinkel, Heinrich and Li, Gang and Liu, Jizhong and Luan, Jian and Niu, Yadong and Sun, Xingwei and Wang, Tianzi and Xiao, Qiyang and Zhang, Junbo and Zhou, Jiahao},
  title = {{MiDashengLM}: Efficient Audio Understanding with General Audio Captions},
  journal = {arXiv preprint arXiv:2508.03983}, year = {2025},
  url = {https://arxiv.org/abs/2508.03983}
}

@article{qwen3omni,
  author = {Xu, Jin and Guo, Zhifang and Hu, Hangrui and Chu, Yunfei and Wang, Xiong and He, Jinzheng and others},
  title = {{Qwen3-Omni} Technical Report},
  journal = {arXiv preprint arXiv:2509.17765}, year = {2025},
  url = {https://arxiv.org/abs/2509.17765}
}

@misc{qwenomniapi,
  author = {{Alibaba Cloud}},
  title = {{Qwen-Omni}: Multichannel Audio Input},
  year = {n.d.},
  url = {https://help.aliyun.com/zh/model-studio/qwen-omni},
  note = {Accessed 7 December 2026}
}

@misc{gptaudio15,
  author = {{OpenAI}},
  title = {{GPT-Audio-1.5} Model},
  year = {2026},
  url = {https://developers.openai.com/api/docs/models/gpt-audio-1.5},
  note = {OpenAI API documentation. Accessed 8 December 2026}
}
\endgroup

\clearpage
\appendix

\section{Task inventory and admission details}
\label{app:inventory}

\begin{figure}[!tp]
\centering
\includegraphics[width=\linewidth]{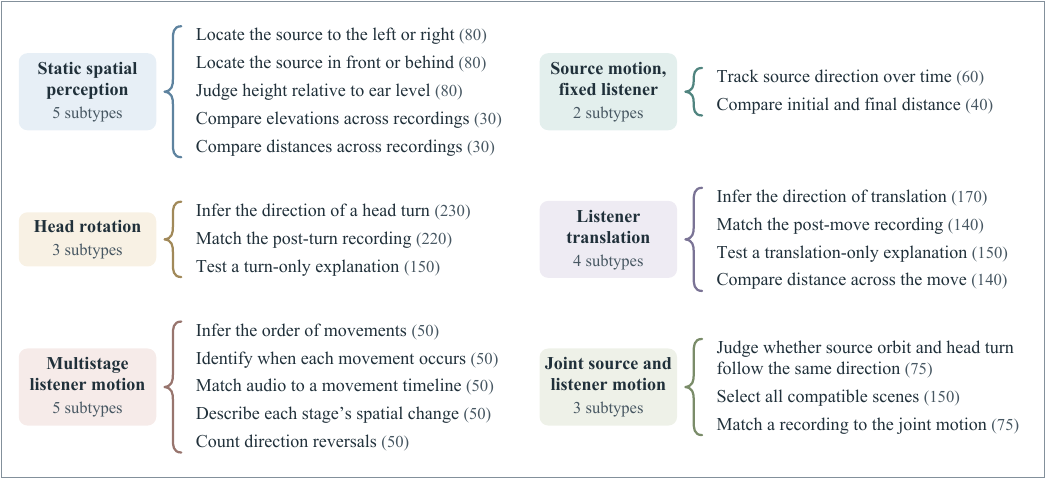}
\caption{Six task families and 22 subtypes. Each of the four audio conditions, pairing FOA and binaural formats with direct-path and reverberant recordings, contains the same questions.}
\label{fig:task-taxonomy}
\end{figure}

Open-ended questions are divided equally among head rotation, listener translation, and multistage motion. In each of the first two families, 50 audio groups support both a yes/no question and an open-ended question. Each question is a separate request to the model. Its ID, motion information, option mapping, and reference answer are the same across the direct-path and reverberant recordings in both formats.

\begin{figure}[!t]
\centering
\includegraphics[width=\textwidth]{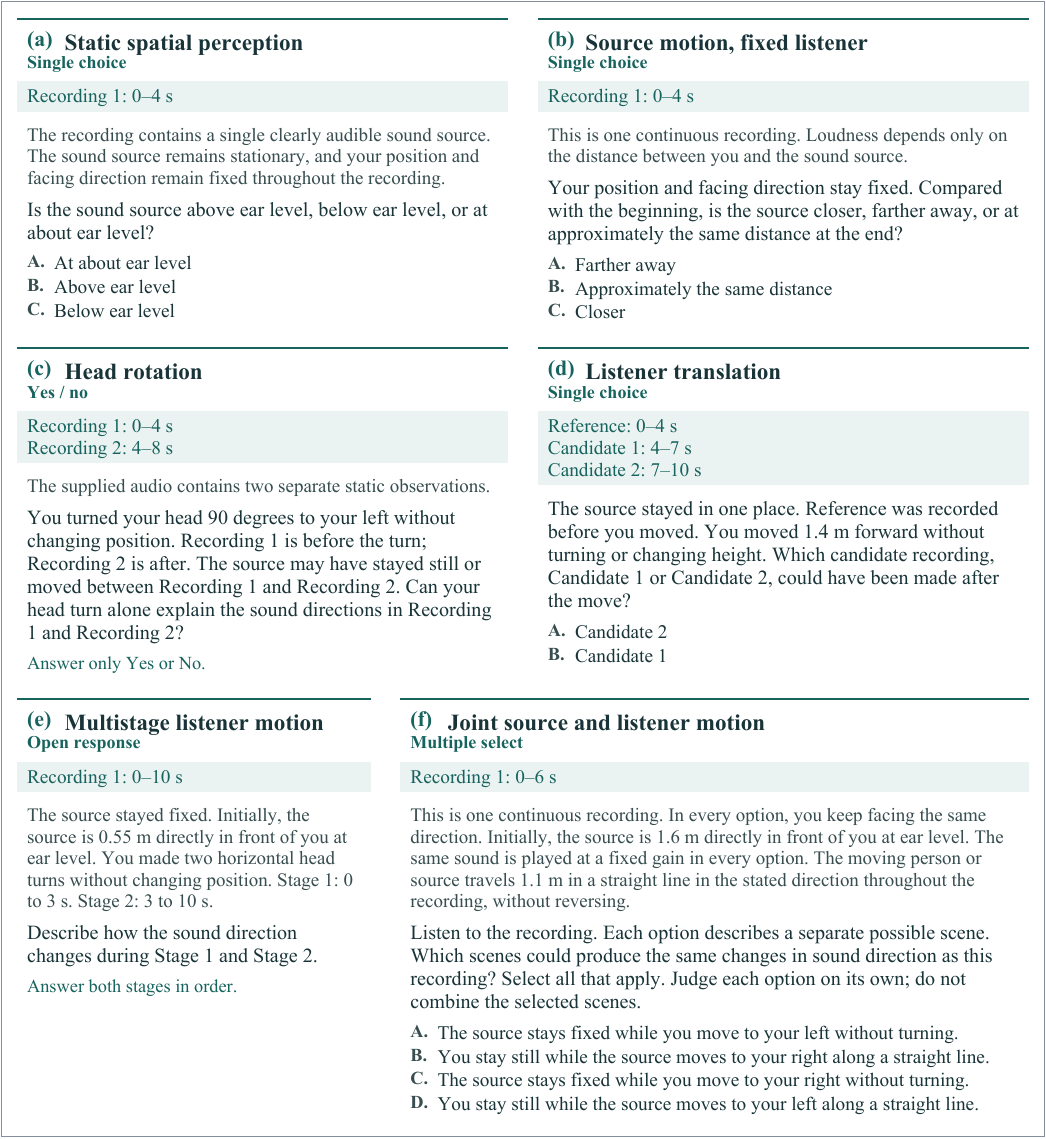}
\caption{Released examples from the six task families, spanning single-choice, yes/no, multiple-select, and open-ended questions. Times identify segments in the supplied audio.}
\label{fig:question-examples}
\end{figure}

\subsection{Answer labels and admission thresholds}
\label{app:labels}

\paragraph{Direction labels.}
Reference answers are categorical functions of \(\mathbf{d}_i\) and \(r_i\). We use the following direction labels:
\begin{equation}
    \lambda_{\mathrm{lat}}(\mathbf{d})=\operatorname{sign}(d_y),
    \qquad
    \lambda_{\mathrm{fb}}(\mathbf{d})=\operatorname{sign}(d_x),
    \qquad
    \lambda_{\mathrm{el}}(\mathbf{d})=
    \begin{cases}
      0, & |\theta|\le5^\circ,\\
      \operatorname{sign}(\theta), & |\theta|\ge20^\circ.
    \end{cases}
    \label{eq:labels}
\end{equation}
Positive values denote left, front, and above; \(\lambda_{\mathrm{el}}=0\) denotes ear level. The lateral label is defined only when \(\phi\) lies at least \(10^\circ\) from the median plane, and the front--back label only when it lies at least \(10^\circ\) from the interaural axis. Elevation labels are undefined for \(5^\circ<|\theta|<20^\circ\). Endpoint questions require each queried label to be defined at the pose where it is queried. For continuous recordings, acoustic validation uses frames where the geometric label on the queried axis is defined. The acoustic checks apply the same labels to estimated directions.

\paragraph{Continuous and endpoint direction checks.}
Among geometrically valid frames, we measured how often the acoustic estimator returned a label and how often its label agreed with the geometry. Both fractions had to reach \(90\%\) in each required recording. A frame with an uncertain acoustic estimate stayed in both denominators. Translation-direction items have seven windows per 4\,s recording, so all seven had to return the correct label at each pose.

\paragraph{Distance labels.}
Distance questions compare the range ratio \(\rho=r_2/r_1\). Under direct-path spherical spreading, \(\Delta L_{\mathrm{dir}}=-20\log_{10}\rho\), so a \(6\)\,dB change corresponds approximately to halving or doubling the range. Room reflections can alter this change, so we verify it in the rendered recordings after correcting for dry-source level changes using Eq.~\eqref{eq:corrected-level}. A \emph{closer} or \emph{farther} label requires a corrected change of at least \(6\)\,dB in the expected direction. An equal-range label permits a corrected change of at most \(0.5\)\,dB in either direction.

\paragraph{What label balance controls.}
\label{app:label-balance}
Among the 80 static left/right items, each combination of true side and displayed option order occurs 20 times. The word \emph{left} therefore has no fixed answer position. Translation-direction questions include 43 forward, 43 backward, 42 leftward, and 42 rightward movements. Translation matching also includes oblique movements whose direction is given in the prompt. In joint-motion multiple selection, two of the four listed scenes satisfy the requested property. Uniform random selection among all nonempty subsets gives exact-match probability \(1/15\). Uniform random selection among pairs of scenes raises it to \(1/6\). Released label frequencies permit stronger descriptive baselines. Choosing the most frequent compatible set of motions separately for rotation and translation yields \(48/150=32.0\%\). Also conditioning on the translation axis given in the question yields \(77/150=51.3\%\). Thus the displayed letters can be balanced even when some sets of motions are more common than others.

\subsection{Rendering and acoustic checks}
\label{app:simulation}

\paragraph{Rendering a scene to a waveform.}
The 225 source IDs comprise 124 RWCP recordings, 7 Freesound recordings, 91 EARS recordings, and 3 files from Wikimedia Commons. The EARS recordings cover 20 speakers. Of the Freesound recordings, one came from ESC-50~\citep{esc50} and six from GISE-51~\citep{gise51}. At a fixed pose, we convolved the source with the impulse response of each output channel. For continuous motion, we sampled responses along the trajectory. For moving-source direction questions, for example, we sampled a pose every 0.1\,s during motion. Between successive poses, we used FFT convolution to filter the same source interval with each response, retaining the preceding source samples needed for the reverberant tail. We crossfaded the outputs over that interval. When range varied, we aligned the direct arrivals to the changing propagation delay. This preserves the source timeline as direction and room reflections change~\citep{AudioWorldSim}. For direct-path FOA, we sampled the source at the emission time corresponding to each arrival, using a sound speed of 343\,m/s. We scaled pressure inversely with source--listener distance and encoded the arrival direction in listener coordinates (Eqs.~\ref{eq:relative} and~\ref{eq:foa-direct}). FOA channels use ACN order $W,Y,Z,X$ and SN3D normalization, with $X$ forward, $Y$ left, and $Z$ up. The simulator produced left and right ear signals directly in both binaural conditions. We rendered four-channel FOA and two-channel binaural masters at 44.1\,kHz. We used NumPy for trajectory and channel calculations, SciPy for FFT convolution and polyphase resampling, and SoundFile for multichannel WAV input and output. We resampled the channels together with a common gain. Section~\ref{app:inference} describes model-specific inputs.

\paragraph{What a recording contains.}
Static localization uses one fixed pose. Height and distance comparisons use two independently rendered poses. Head-turn and listener-translation questions compare stationary observations or present alternative post-action recordings. Within the joint-motion family, a source-orbit comparison also uses two stationary observations. Fixed-listener source-motion items use one continuous recording, including for stationary controls. In the 8\,s source-direction items with motion, the source moves from 1 to 7\,s. Each 5\,s candidate in multistage matching contains a complete two-action trajectory. In the joint-motion family, a compatible-scenes question uses one continuous 6\,s observation, and a recording-matching question presents two 5\,s trajectories. When one WAV contains several recordings, the question gives their segment boundaries. Of the 2,150 distinct questions, 280 have four seconds of audio, 150 have six, 1,085 have eight, and 635 have ten.

\paragraph{Admission checks.}
For continuous stimuli subject to the dry-signal stability check, we measured levels in the 120--6,000 Hz band using 250 ms windows with a 100 ms hop. We required the 90th and 10th percentiles to differ by at most 6 dB, active coverage of at least \(80\%\), and no low-level interval longer than 0.5 s. These criteria limit the extent to which pauses or changes in source level can obscure a spatial change. For speech, we selected a contiguous passage long enough for the item. When an endpoint distance judgment used two speech passages, we kept them in chronological order and rendered the same dry passage at both poses as a control. Let \(L_{i}^{\mathrm{rec}}\) and \(L_{i}^{\mathrm{dry}}\) be the recorded and dry-source levels in dB for the segment rendered at pose \(i\). We estimate the level change attributable to propagation as
\begin{equation}
    \Delta L_{\mathrm{corr}} =
    (L_2^{\mathrm{rec}}-L_1^{\mathrm{rec}}) -
    (L_2^{\mathrm{dry}}-L_1^{\mathrm{dry}}).
    \label{eq:corrected-level}
\end{equation}
For example, an 8\,dB rise in the recording with a 5\,dB rise in the source leaves 3\,dB, below the 6\,dB threshold for an approach. The prompt specifies that loudness depends only on distance in these tasks. Before rendering a continuous source-range trial, we screened the simulated room responses along the proposed path. At each tested pose, we fitted the decay of the omnidirectional FOA channel between $-5$ and $-25$\,dB and extrapolated the time to a 60\,dB decay. We retained candidate poses with decay times between 0.15 and 0.35\,s and $R^2\geq0.90$. After this geometry and decay screening, the distance cue still had to pass in every version of the finished recording. In one layout tested with six non-speech signals, both listener positions were equally far from the source. Even after correction, the reverberant FOA level changed by \(1.69\)--\(1.88\) dB, outside the \(\pm0.5\) dB tolerance for equal range. In another layout, the listener and source grew farther apart, but the level change in reverberant binaural audio was only about \(5.06\)--\(5.10\) dB, below the required 6 dB. In both cases the geometry gave the intended distance relation, yet the rendered audio failed its admission criterion.

\subsection{Relative geometry and room reflections}
\label{app:reflection}

A single-wall image-source calculation~\citep{allen1979image} shows why equal relative geometry does not generally imply equal room responses. Let a point receiver at the listener center and an omnidirectional source lie on the wall normal, at \(\boldsymbol{\ell}_1=(b,0,0)^\top\) and \(\mathbf{s}_1=(a,0,0)^\top\), with a reflecting wall at \(x=0\), \(a>b>\delta>0\), and fixed orientation \(\mathbf{R}_1=\mathbf{R}_2=\mathbf{I}\). Compare two final configurations: in A the source moves by \(+\delta\), while in B the listener moves by \(-\delta\):
\begin{equation}
    \begin{aligned}
      \mathbf{s}_{2,A}&=(a+\delta,0,0)^\top,
      &\boldsymbol{\ell}_{2,A}&=(b,0,0)^\top,\\
      \mathbf{s}_{2,B}&=(a,0,0)^\top,
      &\boldsymbol{\ell}_{2,B}&=(b-\delta,0,0)^\top.
    \end{aligned}
    \label{eq:wall-configurations}
\end{equation}
Both have the same final relative source vector, \(\mathbf{u}_{2,A}=\mathbf{u}_{2,B}=(a-b+\delta,0,0)^\top\). Their direct-path lengths \(r\) therefore match. Mirroring each source across the wall gives different reflected-path lengths \(r'\):
\begin{equation}
    \begin{aligned}
      r_A=r_B&=a-b+\delta,\\
      r'_A&=a+b+\delta,\qquad r'_B=a+b-\delta,\\
      \tau_A^{\mathrm{refl}}-\tau_B^{\mathrm{refl}}
        &=\frac{r'_A-r'_B}{c}=\frac{2\delta}{c},
    \end{aligned}
    \label{eq:wall-reflection}
\end{equation}
where \(c\) is sound speed. These are path lengths to the listener center, not separate ear distances. The reflected arrivals differ despite matching direct geometry; their amplitudes may also differ. Detectability depends on the signal. Our compatible-motion questions concern the directional cue specified in the prompt, which is checked in the rendered recordings. This image-source example explains the distinction; benchmark room responses use SoundSpaces.

\section{Open-ended scoring}
\label{app:rubric}

\subsection{Scoring open-ended explanations}
\label{app:response-example}

\paragraph{Compensation.}
Let \(E_1,E_2\in\{0,1,2\}\) score observations in recordings 1 and 2. Let \(F\) score the fixed-source prediction, \(M\) its comparison to the observed second recording, and \(C\) the explanation. Each unit receives a raw 0, 1, or 2 according to the semantic rubric. The raw score is \(Q_{\mathrm{raw}}=(E_1+E_2)/2+F+M+C\). The effective score uses
\begin{align}
 F' &= \min(F,E_1), \nonumber\\
 M' &= \min(M,F',E_2), \nonumber\\
 C' &= \min(C,M'), \nonumber\\
 Q_{\mathrm{eff}} &= (E_1+E_2)/2 + F'+M'+C'.
\end{align}
Translation rubrics assess both direction and range when the question asks for both.

\paragraph{Temporal description.}
For stage \(j\), let \(S_j\) score the spatial change and \(T_j\) its temporal assignment. The raw score is \(Q_{\mathrm{raw}}=\sum_{j=1}^2(S_j+T_j)\). The effective score is \(Q_{\mathrm{eff}}=\sum_{j=1}^2[S_j+\min(S_j,T_j)]\). Each has a maximum of eight points. Thirty items provide the stage intervals. Twenty ask the model for approximate start and end times. For these 20 items, the judge model extracts the boundaries stated in the answer. Code takes the larger of the two endpoint errors for each stage. An error of at most one second earns two points. An error above one second and at most two seconds earns one point. Larger errors and missing or invalid intervals receive zero temporal credit. For the 30 items with supplied intervals, \(T_j\) measures whether the answer assigns the description to the stated stage.

\paragraph{A scored head-turn response.}
In item \texttt{q\_676d38fd92756cd15808591a}, the listener turns \(90^\circ\) to the right. The source is heard on the right before the turn and on the left afterward. A fixed source would have been heard straight ahead after the turn. On direct-path FOA, Gemini~3.8 Flash described the two sounds as straight ahead and to the right, and predicted that a fixed source would be heard on the left. It correctly identified a mismatch and concluded that the source also moved. This gives \((E_1,E_2,F,M,C)=(0,0,0,2,2)\) and a raw score of 4 out of 8. With zero credit for the observations and prediction, both dependent judgments are capped at zero, giving an effective score of 0 out of 8 against the raw 4.

\begin{table}[!tp]
\centering
\caption{Raw open-ended scores (\% of 400 points per task and condition), before the dependency caps. D/R denote direct-path/reverberant audio. Table~\ref{tab:free-response-results} gives the corresponding capped scores.}
\label{tab:raw-explanations}
\fontsize{9}{10.7}\selectfont
\setlength{\tabcolsep}{4pt}
\begin{tabular*}{\textwidth}{@{\extracolsep{\fill}}lrrrrrr@{}}
\toprule
 & \multicolumn{2}{c}{\shortstack{Head-turn\\explanation}} & \multicolumn{2}{c}{\shortstack{Translation\\explanation}} & \multicolumn{2}{c}{\shortstack{Multistage\\description}}\\
\cmidrule(lr){2-3}\cmidrule(lr){4-5}\cmidrule(lr){6-7}
Model & D & R & D & R & D & R\\
\midrule
\rowcolor{tablegroup}
\multicolumn{7}{c}{\rule{0pt}{2.3ex}\textbf{FOA input}}\\
Qwen3.8-Omni-Flash & 86.25 & 72.25 & 74.25 & 69.50 & 74.25 & \textbf{73.50}\\
Qwen3.8-Omni-Flash (low) & \textbf{93.25} & 75.75 & 76.50 & \textbf{86.75} & 65.75 & 68.75\\
Qwen3.8-Omni-Flash (medium) & 84.50 & \textbf{82.00} & \textbf{76.75} & 83.25 & 65.50 & 66.75\\
Gemini 3.8 Flash & 40.25 & 48.75 & 47.50 & 47.00 & 56.50 & 59.00\\
GPT-audio-1.5 & 35.25 & 24.50 & 19.75 & 30.25 & 42.00 & 39.25\\
\addlinespace[2pt]
Spatial-Omni SO-7B-MIX & 26.00 & 27.50 & 25.75 & 17.25 & 32.50 & 30.00\\
Spatial-Omni SO-30B & 44.50 & 42.25 & 44.75 & 35.63 & 30.00 & 30.00\\
Spatial-Omni SO-7B & 21.25 & 13.50 & 18.13 & 15.38 & 30.00 & 30.25\\
Spatial-Omni SO-AF3 & 18.25 & 24.00 & 7.25 & 8.50 & 43.00 & 37.00\\
Spatial-Omni SO-4B & 14.00 & 36.50 & 4.63 & 29.13 & 38.00 & 36.25\\
JAEGER (audio-only, Neural IV) & 33.00 & 33.00 & 29.25 & 27.38 & 41.00 & 44.25\\
ST-AudioLM & 11.00 & 9.00 & 7.88 & 8.50 & 0.00 & 0.00\\
\addlinespace[2pt]
Qwen2.5-Omni-7B & 30.50 & 29.00 & 27.50 & 29.63 & 44.50 & 43.00\\
Audio Flamingo 3 & 27.00 & 4.00 & 29.13 & 29.88 & 54.50 & 52.75\\
Phi-4-multimodal-instruct & 24.00 & 18.75 & 36.88 & 36.25 & 55.25 & 53.00\\
MiDashengLM-7B-1021-BF16 & 33.00 & 33.00 & 42.13 & 42.88 & 48.50 & 51.00\\
Qwen3-Omni-30B-A3B-Instruct & 53.25 & 45.75 & 54.50 & 53.00 & \textbf{75.00} & 72.50\\
\midrule
\rowcolor{tablegroup}
\multicolumn{7}{c}{\rule{0pt}{2.3ex}\textbf{Binaural input}}\\
Qwen3.8-Omni-Flash & 55.25 & 55.25 & 72.25 & 69.50 & 67.50 & 64.75\\
Qwen3.8-Omni-Flash (low) & 68.50 & 62.75 & \textbf{81.75} & 83.25 & 65.75 & 59.25\\
Qwen3.8-Omni-Flash (medium) & \textbf{74.75} & \textbf{74.25} & 76.00 & \textbf{83.50} & 61.25 & 60.50\\
Gemini 3.8 Flash & 31.25 & 40.75 & 50.75 & 49.00 & 56.50 & 65.00\\
GPT-audio-1.5 & 25.00 & 16.25 & 29.50 & 38.50 & 39.50 & 44.25\\
\addlinespace[2pt]
AURA & 9.00 & 3.25 & 12.38 & 21.25 & 21.50 & 18.00\\
MiDashengLM-Spatial & 7.25 & 12.25 & 22.00 & 24.13 & 27.50 & 32.25\\
BAT & 8.50 & 8.50 & 13.50 & 9.50 & 0.00 & 0.00\\
OWL & 0.00 & 0.00 & 0.00 & 0.00 & 0.00 & 0.00\\
\addlinespace[2pt]
Qwen2.5-Omni-7B & 31.50 & 36.50 & 30.38 & 31.38 & 39.25 & 41.75\\
Audio Flamingo 3 & 18.00 & 2.25 & 34.75 & 38.00 & 52.25 & 51.75\\
Phi-4-multimodal-instruct & 20.00 & 16.50 & 36.13 & 36.13 & 50.50 & 53.25\\
MiDashengLM-7B-1021-BF16 & 33.00 & 33.00 & 42.25 & 41.75 & 50.75 & 50.50\\
Qwen3-Omni-30B-A3B-Instruct & 53.00 & 52.25 & 59.25 & 57.25 & \textbf{72.25} & \textbf{77.00}\\
\bottomrule
\end{tabular*}
\end{table}

\subsection{Judge model agreement}

\paragraph{Agreement between human raters and the judge model.}
\label{app:judge-agreement}
Four human raters independently and blindly scored 120 archived model responses to open-ended questions, using the rubric given to the judge model. The responses include both reasoning configurations of Qwen3.8-Omni-Flash and are stratified by open-ended task and by whether the judge model awarded zero, partial or full credit. Each rater scored 528 units: five per compensation response for 80 responses, and \(S_j\) and \(T_j\) per stage for 40 temporal descriptions. For the 16 self-timed descriptions, raters recorded the stated stage boundaries instead of \(T_j\), and code scored them. Human unit scores matched the judge model in 96.6\% of 2,112 rater--unit comparisons, with a mean quadratic-weighted \(\kappa\) of 0.94 (95\% CI 0.91--0.96). This is slightly below agreement among the raters, 97.9\% with a mean pairwise \(\kappa\) of 0.96 and Fleiss' \(\kappa\) of 0.96. After the dependency caps, the judge model's score correlated with the per-unit median of the four raters at \(r=0.99\), with a mean absolute difference of 0.13 of eight points. The mean difference was \(-0.02\) points (95\% CI \(-0.10\) to \(0.07\)), so the judge model showed no net leniency. The \(\kappa\) interval resamples responses 2,000 times, and the difference interval is a paired \(t\) interval.

\section{Human evaluation}
\label{app:human-study}

\paragraph{Completed listener evaluation.}
Eight listeners each completed 84 browser-based trials. All answered the same 42 questions, seven per task family, once with direct-path binaural audio and once with reverberant binaural audio. The subset contains 29 single-choice, eight yes/no, three multiple-select and two open-ended questions. Each listener thus gave 40 selection answers and two open-ended answers per condition, for 672 responses overall (640 selection and 32 open-ended answers). We selected questions using task type, public conditions, scene geometry and binaural admission records, independently of model and listener scores. The subset contains 41 non-speech questions and one speech question. We minimized reliance on front--back discrimination while retaining three head-turn judgments that require it.

Two order lists reversed which acoustic condition a listener heard first for each question, with four listeners per list. Each block contained 42 trials, comprising 21 direct-path and 21 reverberant recordings. The two versions of each question appeared 42 positions apart. Nineteen questions used continuous playback. For the other 23, separate players presented the segments at their original recording boundaries, preserving the stereo samples and relative levels. Listeners could replay recordings and resume saved progress. Models received a single concatenated WAV for questions with several recordings, so the presentations differed.

We estimated uncertainty by independently resampling the eight listeners and 40 answer-selection IDs with replacement, using the same draws for both acoustic conditions. Across 20,000 replicates with seed 20261128, the percentile 95\% interval was [66.25, 86.88] on direct-path audio and [67.81, 87.19] on reverberant audio. The direct-minus-reverberant difference was \(-0.94\) [\(-7.81\), \(+6.56\)] percentage points, which includes zero. These intervals describe the recruited listeners and selected questions. The 32 open-ended answers cover only two distinct questions.

\paragraph{Models on the human question subset.}
Table~\ref{tab:human-model-subset} uses the same 40 selection question IDs and both binaural conditions for humans and selected models. All 80 question-condition pairs use identical archived audio hashes. Each model contributes one response per pair, whereas the human counts pool eight listeners. Human participants could replay recordings and use separate players for 23 multi-recording questions; models received concatenated WAV files. Historical prompt wording also differs across some responses, including six question IDs between the Qwen reasoning configurations. We therefore report descriptive same-item results without a significance test for the human--model gap.

\begin{table}[!htb]
\caption{Human and model results on the same binaural subset. Entries give correct responses/total and accuracy (\%).}
\label{tab:human-model-subset}
\centering\small
\setlength{\tabcolsep}{5pt}
\begin{tabular*}{\textwidth}{@{\extracolsep{\fill}}lrrr@{}}
\toprule
Respondent & Direct path & Reverberant & Combined\\
\midrule
Humans, eight listeners & 247/320 (77.19\%) & 250/320 (78.13\%) & 497/640 (77.66\%)\\
Qwen3.8-Omni-Flash & 19/40 (47.50\%) & 21/40 (52.50\%) & 40/80 (50.00\%)\\
Qwen3.8-Omni-Flash (low) & 27/40 (67.50\%) & 21/40 (52.50\%) & 48/80 (60.00\%)\\
Qwen3.8-Omni-Flash (medium) & 25/40 (62.50\%) & 24/40 (60.00\%) & 49/80 (61.25\%)\\
Gemini 3.8 Flash & 19/40 (47.50\%) & 17/40 (42.50\%) & 36/80 (45.00\%)\\
MiDashengLM-Spatial & 17/40 (42.50\%) & 19/40 (47.50\%) & 36/80 (45.00\%)\\
\bottomrule
\end{tabular*}
\end{table}

\section{Additional evaluation results}
\label{app:results}

\subsection{Results by response format and model group}
\paragraph{Performance by response format.}
\label{app:response-formats}
Table~\ref{tab:open-profiles} reports closed-set accuracy by response format for the complete benchmark-question runs. These reference runs retain the original questions on every item, including the localization items for which the main table uses directly supported prompts. Single-choice questions account for 1,650 items and 82.5\% of the overall selection score. This weighting helps explain how a model can lead overall while rarely selecting every compatible cause. On direct-path FOA, Qwen3.8-Omni-Flash correctly answers 993 single-choice questions, 223 more than Gemini. On the 150 multiple-select questions, Gemini identifies the complete set in 61 more cases than Qwen.

\begin{table}[!tp]
\centering
\caption{Closed-set accuracy (\%) on direct-path audio by response format. Each condition includes 1,650 single-choice, 200 yes/no and 150 multiple-select questions.}
\label{tab:open-profiles}
\small
\setlength{\tabcolsep}{4pt}
\begin{tabular}{@{}llrrr@{}}
\toprule
Model & Input & Single choice & Yes/no & Multiple select\\
\midrule
Qwen3.8-Omni-Flash & FOA & 60.18 & 50.00 & 12.00\\
Qwen3.8-Omni-Flash (low) & FOA & 80.42 & 76.00 & 74.00\\
Qwen3.8-Omni-Flash (medium) & FOA & 81.64 & 75.00 & 77.33\\
Gemini 3.8 Flash & FOA & 46.67 & 47.50 & 52.67\\
GPT-audio-1.5 & FOA & 29.15 & 41.00 & 3.33\\
Spatial-Omni SO-7B-MIX & FOA & 51.03 & 50.00 & 1.33\\
Spatial-Omni SO-30B & FOA & 49.52 & 47.00 & 6.67\\
Spatial-Omni SO-7B & FOA & 48.48 & 50.00 & 1.33\\
Spatial-Omni SO-AF3 & FOA & 46.79 & 39.50 & 1.33\\
Spatial-Omni SO-4B & FOA & 44.55 & 50.00 & 1.33\\
JAEGER (audio-only, Neural IV) & FOA & 42.48 & 54.50 & 2.00\\
ST-AudioLM & FOA & 36.79 & 50.00 & 0.00\\
\midrule
Qwen3.8-Omni-Flash & Binaural & 53.03 & 50.00 & 14.67\\
Qwen3.8-Omni-Flash (low) & Binaural & 58.91 & 58.00 & 68.67\\
Qwen3.8-Omni-Flash (medium) & Binaural & 59.64 & 60.00 & 81.33\\
Gemini 3.8 Flash & Binaural & 47.58 & 49.00 & 50.00\\
GPT-audio-1.5 & Binaural & 29.82 & 39.00 & 7.33\\
AURA & Binaural & 43.64 & 56.00 & 2.67\\
MiDashengLM-Spatial & Binaural & 43.94 & 50.00 & 2.67\\
BAT & Binaural & 11.64 & 48.50 & 0.00\\
OWL & Binaural & 4.85 & 0.00 & 0.00\\
\bottomrule
\end{tabular}
\end{table}

\paragraph{General audio baselines.}
\label{app:general-bases}

Five general audio baselines receive the original WAVs in all four conditions, with their official frontends handling the channels. These runs differ from the single-channel A arms of the controlled comparisons. Table~\ref{tab:profiles} gives their closed-set accuracy in each condition. Pooled closed-set accuracy ranges from 40.93\% to 41.85\%, close to the 41.04\% uniform random baseline. Qwen3-Omni-30B-A3B-Instruct has the highest open-ended score among these baselines (31.23\%). All 600 of its multiple-select responses reach the 256-token limit; none earns full-set credit. These results reflect the evaluated decoding configuration as well as the underlying models. Table~\ref{tab:translation-errors} separately gives the translation-direction responses of Qwen3.8-Omni-Flash on direct-path FOA.

\begin{table}[!tp]
\centering\small
\caption{Qwen3.8-Omni-Flash translation-direction confusion counts on direct-path FOA. Rows give actual listener movements; columns give predicted movements.}
\label{tab:translation-errors}
\setlength{\tabcolsep}{3pt}
\begin{tabular}{@{}lrrrrr@{}}
\toprule
Actual movement & Left & Right & Forward & Back & Total\\
\midrule
Left & 3 & 39 & 0 & 0 & 42\\
Right & 42 & 0 & 0 & 0 & 42\\
Forward & 29 & 14 & 0 & 0 & 43\\
Backward & 21 & 22 & 0 & 0 & 43\\
\midrule
Total & 95 & 75 & 0 & 0 & 170\\
\bottomrule
\end{tabular}
\end{table}

\subsection{Prompts, parsing, and model interfaces}
\paragraph{Benchmark-prompt reference and parsing.}
\label{app:prompt-reference}
Table~\ref{tab:prompt-reference} retains the complete benchmark-prompt reference for Qwen3.8-Omni-Flash, Gemini 3.8 Flash, GPT-audio-1.5, and the spatial audio models. These rows use the original benchmark questions throughout, including localization questions evaluated with directly supported prompts in the main table. Unparsed answers count as incorrect. The five general baselines use the same benchmark-prompt protocol in the main tables and Appendix~\ref{app:general-bases}.

\begin{table}[!tp]
\centering\small
\caption{Closed-set accuracy and unparsed answers using the complete benchmark questions. D/R denote direct-path/reverberant audio.}
\label{tab:prompt-reference}
\setlength{\tabcolsep}{2.9pt}
\begin{tabular}{@{}lllrrr@{}}
\toprule
 & & & \multicolumn{2}{c}{Closed-set accuracy (\%)} & Unparsed answers\\
\cmidrule(lr){4-5}
Model & Input & Reasoning & D & R & D / R\\
\midrule
Qwen3.8-Omni-Flash & FOA & -- & 55.55 & 56.10 & 10 / 8\\
Qwen3.8-Omni-Flash & FOA & low & 79.50 & 71.60 & 20 / 21\\
Qwen3.8-Omni-Flash & FOA & medium & \textbf{80.65} & \textbf{73.05} & 13 / 19\\
Gemini 3.8 Flash & FOA & medium & 47.20 & 47.40 & 0 / 1\\
GPT-audio-1.5 & FOA & -- & 28.40 & 28.45 & 720 / 752\\
Spatial-Omni SO-7B-MIX & FOA & -- & 47.20 & 46.45 & 7 / 2\\
Spatial-Omni SO-30B & FOA & -- & 46.05 & 45.65 & 0 / 0\\
Spatial-Omni SO-7B & FOA & -- & 45.10 & 45.50 & 5 / 0\\
Spatial-Omni SO-AF3 & FOA & -- & 42.65 & 44.35 & 0 / 3\\
Spatial-Omni SO-4B & FOA & -- & 41.85 & 40.95 & 0 / 0\\
JAEGER (audio-only, Neural IV) & FOA & -- & 40.65 & 40.75 & 1 / 1\\
ST-AudioLM & FOA & -- & 35.35 & 31.05 & 553 / 566\\
\midrule
Qwen3.8-Omni-Flash & Binaural & -- & 49.85 & 50.35 & 14 / 12\\
Qwen3.8-Omni-Flash & Binaural & low & 59.55 & 57.90 & 31 / 40\\
Qwen3.8-Omni-Flash & Binaural & medium & \textbf{61.30} & \textbf{61.50} & 7 / 5\\
Gemini 3.8 Flash & Binaural & medium & 47.90 & 49.15 & 1 / 2\\
GPT-audio-1.5 & Binaural & -- & 29.05 & 29.40 & 690 / 686\\
AURA & Binaural & native & 41.80 & 40.80 & 119 / 135\\
MiDashengLM-Spatial & Binaural & -- & 41.45 & 41.90 & 0 / 0\\
BAT & Binaural & -- & 14.45 & 13.95 & 1,419 / 1,433\\
OWL & Binaural & -- & 4.00 & 3.40 & 1,841 / 1,849\\
\midrule
Random & --- & --- & 41.04 & 41.04 & ---\\
\bottomrule
\end{tabular}
\end{table}

\paragraph{Native prompts and task adapters.}
\label{app:native-interfaces}
\label{app:native-prompts}

The main tables use directly supported, single-stage native queries for 240 BAT, 160 OWL, 240 AURA, 280 MiDashengLM-Spatial, and 240 JAEGER questions per acoustic condition. Other questions use the complete benchmark prompt. BAT, AURA, and JAEGER native queries cover the three static direction axes; OWL covers left/right and front/back; MiDashengLM-Spatial also covers continuous source-range change. Native errors remain incorrect. All open-ended scores use the completed, semantically scored benchmark-prompt responses. No main-table answer uses a preliminary localization call followed by another task query or a comparison across separately estimated positions.

Table~\ref{tab:native-diagnostics} compares ordinary questions with the archived native-format or adapted workflow on exactly the same question IDs. The compared subsets differ across models. For BAT, the adapted column includes a generic task wrapper and a two-stage motion adapter as well as its original localization prompts. For OWL, 210 of the 370 questions compare separate localization estimates; JAEGER's subset includes 30 two-recording height comparisons. These composite results are reported here separately from the single-stage main evaluation.

\begin{table}[!tp]
\centering\small
\caption{Same-item interface comparisons (\%). D/R denote direct-path/reverberant audio. Adapted workflows can include additional localization calls.}
\label{tab:native-diagnostics}
\setlength{\tabcolsep}{7pt}
\begin{tabular}{@{}lrrr@{}}
\toprule
Model & $n$ per condition & Ordinary, D/R & Native/adapted, D/R\\
\midrule
BAT & 2,000 & 14.45 / 13.95 & 21.35 / 20.40\\
OWL & 370 & 11.89 / 9.46 & 17.30 / 17.30\\
AURA & 240 & 58.75 / 54.58 & 64.17 / 59.58\\
MiDashengLM-Spatial & 280 & 54.64 / 61.07 & 55.00 / 63.93\\
JAEGER (audio-only, Neural IV) & 270 & 34.44 / 37.41 & 29.26 / 28.52\\
\bottomrule
\end{tabular}
\end{table}

Respecting supported prompts and readouts matters, but adaptation does not uniformly improve performance. AURA improves by 5.42/5.00 percentage points and MiDashengLM-Spatial by 0.36/2.86 on their matched subsets. JAEGER instead loses 5.19/8.89 percentage points. BAT and OWL improve on their broader adapted subsets, but those changes also involve intermediate localization or segmentation and cannot be attributed to wording alone. OWL returns the same location for all 1,160 calls in its localization pilot; these results do not establish reliable localization of changing sources. Its ordinary head-rotation responses produce no correct answers in either acoustic condition and generally fail to supply the requested answer type.

\paragraph{Supplementary input and interface diagnostics.}
\label{app:input-diagnostics}

\textit{Two-stage head-turn adaptation.}
BAT's motion adapter first estimates source locations with its localization prompt, then supplies the model's estimated locations, the complete recording, and the original motion question in a second query. This is an evaluation-specific adapter, not an official BAT head-turn template. It answers 123/230 direct-path and 125/230 reverberant turn-direction questions correctly, and 49/100 and 52/100 fixed-source consistency questions. None of the 220 post-turn matching responses per condition supplies a usable candidate answer. Across all 550 head-rotation questions, accuracy is therefore 31.27\%/32.18\%. Each condition requires 1,320 intermediate localization calls plus 550 final task calls. These results are excluded from the main tables and figures, which use ordinary complete questions for these tasks. OWL has no archived native head-turn evaluation.

\textit{Segmented versus concatenated input.}
We compared the two input formats for ten non-speech candidate-matching questions in each binaural condition. MiDashengLM-Spatial answers 5/10 direct-path and 7/10 reverberant questions correctly with concatenated input, compared with 4/10 and 5/10 with segmented input. The totals are 12/20 and 9/20 question-condition pairs. This small pilot does not demonstrate an accuracy advantage for segmentation; it does not establish the effect on the full benchmark.

\subsection{Diagnostic and statistical protocols}
\paragraph{Reasoning-mode follow-up.}
\label{app:reasoning}

Qwen3.8-Omni-Flash uses temperature zero, multichannel input, and final-answer limits of 1,024 tokens for closed-set questions and 4,096 for open-ended questions in all three settings. The default run uses \texttt{reasoning\_effort=none}; the follow-ups set it to \texttt{low} or \texttt{medium}. Low completes 7,987/8,000 closed-set requests and medium 7,999/8,000; all remaining requests are retained as incorrect. Both follow-ups complete all 600 open-ended requests. No completed low closed-set response is truncated; 112 cannot be parsed. The median closed-set reasoning-token counts are 529 for low and 750 for medium, in addition to the final-answer allowance. These settings therefore use different computation budgets.
All three settings use the same audio, option text, order, and answer mappings.

Table~\ref{tab:reasoning-subtasks} reports results for selected direct-path FOA subtypes. Across all four conditions, closed-set accuracy was 52.96\% by default, 67.14\% with low reasoning, and 69.13\% with medium reasoning, counting failed requests as incorrect. The default and medium runs answered the same questions, so we compared them with exact McNemar tests. Pooled over the four conditions, the default configuration answered 4,237 of 8,000 correctly and the medium configuration 5,530, with \(p<0.001\) in each condition. Section~\ref{sec:reasoning} summarizes the paired comparison by task family.

\begin{table}[!tp]
\centering\small
\caption{Qwen3.8-Omni-Flash reasoning settings on selected direct-path FOA subtypes. Scores are correct counts on the same question IDs in direct-path FOA.}
\label{tab:reasoning-subtasks}
\begin{tabular}{@{}lrrrr@{}}
\toprule
Subtype & Questions & Default & Low & Medium\\
\midrule
Static left/right & 80 & 75 & 78 & 78\\
Static front/back & 80 & 79 & 80 & 73\\
Static height & 80 & 80 & 76 & 70\\
Head-turn direction & 230 & 116 & 175 & 170\\
Head-turn consistency & 100 & 50 & 99 & 95\\
Post-turn matching & 220 & 110 & 163 & 190\\
Translation direction & 170 & 3 & 132 & 143\\
Post-translation matching & 140 & 92 & 107 & 109\\
Translation consistency & 100 & 50 & 53 & 55\\
Translation range change & 140 & 128 & 120 & 127\\
Motion order & 50 & 9 & 45 & 22\\
Timed recording matching & 50 & 20 & 38 & 42\\
Joint recording matching & 75 & 36 & 71 & 74\\
Source orbit versus head turn & 75 & 37 & 60 & 62\\
Compatible scenes, multiple select & 150 & 18 & 111 & 116\\
\bottomrule
\end{tabular}
\end{table}

The same semantic scoring protocol evaluates the 600 open-ended answers from each reasoning-enabled run, using only final answers. For medium versus default, the open-ended score on 440 paired responses rises from 1,863/3,520 (52.93\%) to 2,262/3,520 (64.26\%). Compensation questions alone improve from 52.72\% to 65.81\%. Tables~\ref{tab:free-response-results} and~\ref{tab:raw-explanations} give the open-ended scores and the corresponding raw scores for all three reasoning settings. On the 40 paired multistage responses, the open-ended score falls from 55.00\% to 48.75\%. These descriptive results do not establish a uniform improvement in temporal explanations.

\paragraph{Text-only diagnostic protocol.}
\label{app:text-diagnostic}

The diagnostic excludes 240 static axis-label questions and retains 1,760 answer-selection questions. Both text conditions remove audio and use the same answer instruction. Blind prompts retain public actions and options. Observed prompts add geometry-derived listener-relative descriptions, usually coarse directions and distance, with the task-specific information needed to determine an answer. An additional diagnostic split separates 300 observation-comparison questions, all three-choice items. The other 1,460 comprise 890 binary-choice, 50 three-choice, 170 four-choice, 200 yes/no, and 150 four-option multiple-select questions. Their uniform random baselines are 33.33\% and 42.07\%, respectively; the full diagnostic baseline is 40.58\%.

GPT-6.1 Sol uses medium reasoning and an 8,192-token limit that includes reasoning. Qwen3.8-Omni-Flash uses a 1,024-token final-answer limit with reasoning disabled, low, or medium; reasoning tokens are additional. The eight local models use greedy decoding and 256 new tokens through their native text paths, without calling audio or spatial encoders. Each uses its archived audio-evaluation prompt format with the audio placeholders removed. Spatial-Omni SO-7B and SO-7B-MIX therefore use raw prompts, whereas their Qwen2.5 baseline uses its chat template. Weight and prompt-format differences are combined in those cross-model comparisons.

Generation limits constrain some results. Qwen3.8-Omni-Flash truncates 217 of 3,520 responses, all in multiple selection; neither low nor medium has truncated responses. SO-7B and SO-7B-MIX truncate 3,513 and 3,360 responses, with 914 and 586 unresolved answers, respectively. Their low scores therefore do not by themselves isolate spatial reasoning. MiDashengLM-Spatial and JAEGER provide less confounded examples: both reach 99.00\% on observed comparison questions, yet remain around the 42.07\% action baseline. MiDashengLM-Spatial has no truncation, and JAEGER has one truncated observed response. The supplied text can also reveal simple answer patterns, including reversal counts or repeated reference descriptions. Near-perfect observed-text performance establishes that the encoded questions are solvable, rather than establishing equally strong auditory inference.

Spatial adaptation does not consistently improve this text diagnostic. Under observed prompts, MiDashengLM-Spatial answers 899/1,760 questions correctly versus 855/1,760 for its comparison model. JAEGER answers 889 versus 894 for Qwen2.5-Omni-7B. SO-7B and SO-7B-MIX score below their comparison model, with the prompt-format and truncation qualifications above. These comparisons concern the evaluated checkpoints and inference settings.

\paragraph{Inference and statistical details.}
\label{app:inference}

Main results use supported single-call queries; composite adapters remain in Appendix~\ref{app:native-interfaces}. The general baselines are Qwen2.5-Omni-7B~\citep{qwen25omni}, Audio Flamingo 3~\citep{audioflamingo3}, Phi-4-multimodal-instruct~\citep{phi4multimodal}, MiDashengLM-7B-1021-BF16~\citep{midashengbase}, and Qwen3-Omni-30B-A3B-Instruct~\citep{qwen3omni}. We use the Instruct checkpoint for Qwen3-Omni and no AF-Think adapter for Audio Flamingo 3. Local generation limits are 256 new tokens, except AURA's 384-token limit. Qwen3.8-Omni-Flash uses 1,024 final-answer tokens for answer-selection questions and 4,096 for open-ended questions; low and medium reasoning tokens are outside those limits. Gemini's 4,096-token budget includes reasoning. GPT-audio-1.5 uses a 256-token limit, with 186 initially truncated open-ended answers rerun at 2,048. Some matched monaural open-ended answers also have archived 1,024-token repairs. These differences, together with differences in the audio frontends, limit what comparisons across models can establish about their architectures.

For Qwen3.8-Omni-Flash, Gemini 3.8 Flash, and GPT-audio-1.5, we paired closed-set answers by question ID and kept each question's four renderings together. Within a question, we averaged the FOA-minus-binaural difference over the two acoustic conditions and the reverberant-minus-direct difference over the two formats. We drew 2,000 question IDs with replacement in each of 5,000 replicates and used the 2.5th and 97.5th percentiles (seed 0). Throughout the paper, brackets after an estimate give these 2.5th and 97.5th percentiles of the bootstrap distribution. The format differences in percentage points were $+5.7$ [3.9, 7.6] for Qwen, $-1.2$ [$-3.1$, 0.6] for Gemini, and $-0.8$ [$-2.0$, 0.3] for GPT. The corresponding acoustic differences were $+0.5$ [$-0.7$, 1.8], $+0.7$ [$-1.2$, 2.6], and $+0.2$ [$-0.9$, 1.3]. For the selection controls, we resampled 2,000 IDs, keeping both renderings together. We recomputed the SO-30B contrasts from the archived A/B/C responses using the same 5,000-draw question-cluster bootstrap and seed 0. For the open-ended SO-7B-MIX comparison, we resampled within each of its three task types. These intervals describe variation over the evaluated questions.

The reverberation penalty on static perception concentrated on the vertical axis. Pooling the three settings on FOA with 240 items per axis in each condition, static perception fell from 226 to 187 on elevation ($-16.25$ percentage points), from 232 to 218 on front/back ($-5.83$), and from 231 to 222 on lateral items ($-3.75$). This ordering matches the reflection term in Eq.~\eqref{eq:reflected-response}: added reflections corrupt the vertical channel ratio $Z/W$ most and the lateral ratio $Y/W$ least.

\end{document}